\documentclass[16pt,superscriptaddress,showpacs,preprintnumbers,amsmath,amssymb,floatfix,prd]{revtex4}
\usepackage{graphicx}
\usepackage{dcolumn}
\usepackage{bm}
\usepackage{hyperref}
\usepackage{natbib}
\usepackage{url}
\hypersetup{colorlinks,citecolor=cyan}
\hypersetup{
    colorlinks=true,
    linkcolor=cyan,
    filecolor=cyan,
    urlcolor=cyan,
    }

\usepackage{orcidlink}

\begin{document}

\title{Shadow and massive particle deflection by Bocharova-Bronnikov-Melnikov-Bekenstein black holes}

\author{Anikul Islam\orcidlink{0009-0001-4929-5298}}%
\email{anikulislam0025@gmail.com }
\affiliation{%
Department of Mathematics, Jadavpur University, Kolkata 700032, West Bengal, India}

 \author{Farook Rahaman\orcidlink{0000-0003-0594-4783}}
\email{rahaman@associates.iucaa.in}
\affiliation{Department of Mathematics, Jadavpur University, Kolkata 700032, West Bengal, India}

\author{Nayan Sarkar\orcidlink{0000-0002-3489-6509}}
\email{ nayan.mathju@gmail.com}
\affiliation{Department of Mathematics, Karimpur Pannadevi College, Karimpur-741152, Nadia, West Bengal, India}

\author{Md Khalid Hossain\orcidlink{0009-0000-0885-1377}}%
\email{mdkhalidhossain600@gmail.com }
\affiliation{%
Department of Mathematics, Jadavpur University, Kolkata 700032, West Bengal, India}

\author{Ruhul Amin}
\email{ramin@ewubd.edu}
\affiliation{Department of Mathematical and Physical Sciences, East West University, Dhaka 1212, Bangladesh}

\date{\today}

\begin{abstract}

In this work, we investigate the deflection angle of a massive particle in the gravitational field of the Bocharova-Bronnikov-Melnikov-Bekenstein (BBMB) black holes using the Jacobi metric framework. To evaluate the deflection angle, we employ two complementary methods: the approach developed by Rindler and Ishak, and a geometric method based on the application of the Gauss–Bonnet theorem in the Jacobi metric space. We analyze how the black hole’s total mass as well as the mass and velocity of the particle, influence the resulting deflection angles. A comparative graphical analysis is carried out to highlight the differences and consistency between the two approaches. Furthermore, we briefly examine the image properties and the shadow cast of the present black holes.

\end{abstract}

\maketitle

\section{Introduction}

The landmark observation of the first neutron star merger \cite{abbott2016observation} ushered in a new era of gravitational wave astronomy. Since the direct detection of gravitational waves, a wide range of modified gravity theories have come under increased scrutiny as many face significant theoretical and observational challenges. In this context, gravitational lensing has emerged as a powerful and indispensable probe of gravity. In general relativity, light rays passing close to a massive object are bent by its gravitational field, a phenomenon referred to as gravitational lensing. The earliest theoretical and observational confirmations of light deflection were provided by Cavendish, Soldner and Einstein through their pioneering studies \cite{Will1988CavendishSoldner}.

Gravitational lensing is commonly classified into three regimes: strong lensing, weak lensing and microlensing \cite{bartelmann2001weak,cunha2015shadows}. Among these, weak gravitational lensing has proven to be a particularly effective tool for estimating the masses of various astrophysical systems. Remarkably, it allows for mass determination without prior knowledge of an object’s internal composition or dynamical state. Furthermore, weak lensing plays a crucial role in probing the accelerated expansion of the Universe and in distinguishing between dark energy models and modifications of gravity. Seminal contributions in this area include the derivation of the lens equation for the Schwarzschild black hole by Ellis and Virbhadra \cite{virbhadra2000schwarzschild}, followed by a more detailed analysis by Virbhadra \cite{virbhadra2009relativistic}. Since then, numerous studies have investigated gravitational lensing by a wide variety of compact objects such as black holes, wormholes, naked singularities and related exotic configurations \cite{javed2020weak,bartelmann2010gravitational,keeton1998optical,bozza2002gravitational,chen2009strong,eiroa2002reissner,bhadra2003gravitational,whisker2005strong,nandi2006gravitational,mao1991gravitational,hoekstra2004properties,virbhadra2002gravitational,gurtug2019effect,virbhadra2000schwarzschild,ouguzhan2019gravitational,gallo2011gravitational,crisnejo2018expressions,sharif2015strong,gibbons1993no,edery1998classical,bodenner2003deflection,nakajima2012deflection,cao2018weak,wang2019xie}.

A major observational breakthrough occurred in 2019, when the Event Horizon Telescope (EHT) collaboration released the first image of superheated plasma orbiting the supermassive object in the center of the galaxy $M87$ \cite{akiyama2019firstl1,akiyama2019firstl2,akiyama2019firstl3,akiyama2019firstl4,akiyama2019firstl5,akiyama2019firstl6,akiyama2021firstl7,akiyama2021firstl8,akiyama2023firstl9}. This achievement was later followed by observations of Sagittarius $A^\ast$, the compact radio source at the core of the Milky Way galaxy \cite{akiyama2022first1,akiyama2022first2,akiyama2022first3,akiyama2022first4,akiyama2022first5,akiyama2022first6}. Together, these results provide compelling evidence for the existence of supermassive black holes. Moreover, forthcoming advances in very long baseline interferometry exemplified by projects such as gravity \cite{abuter2018detection,amorim2019test,abuter2019geometric,gravity2019scalar,abuter2020detection,abuter2020flux} are expected to enable unprecedented precision tests of general relativity in the strong field limit. Such developments will significantly expand our ability to probe gravitational theories beyond those constrained by weak field observations \cite{yunes2013gravitational}.

These remarkable advances trace their conceptual origins to the paradigm shift introduced by general relativity over Newtonian gravity whose first observational verification came from the deflection of light by massive bodies. Gravitational lensing which arises from the curvature of spacetime induced by mass-energy, represents a fundamental manifestation of the interaction between gravity and the trajectories of both massive and massless particles. The phenomenon was famously confirmed during the year 1919 solar eclipse by the Eddington \cite{dyson1923determination} and Sobral \cite{crispino2020first,crispino2020october} expeditions. Since then, gravitational lensing has greatly enhanced our observational reach, allowing stars, black holes, galaxies and even galaxy clusters to function as natural cosmic lenses \cite{congdon2018principles}.

A particularly influential contribution in this domain was made by Virbhadra and Ellis \cite{virbhadra2000schwarzschild} who systematically analyzed gravitational lensing by a Schwarzschild black hole. Their work introduced key concepts such as the divergence of the deflection angle and the formation of multiple images. Central to this framework is the photon sphere \cite{claudel2001geometry} defined as the surface on which light can orbit a compact object. This concept applies to any spherically symmetric spacetime and plays a pivotal role in the formation of observable images around compact astrophysical sources.

The applications of this formalism have been extensively explored in the literature. General frameworks have been developed and employed to study supermassive black holes, stellar orbits, and light deflection by compact objects across a wide range of astrophysical settings \cite{furtado2021strong,keeton2006formalism2,keeton2006formalism3}.

In our earlier work \cite{hossain2024gravitational}, we examined the deflection of massive particles in the spacetime of the Joshi–Malafarina–Narayan (JMN) naked singularity using both the Rindler–Ishak and Gauss–Bonnet approaches. A detailed comparison between these two methods was presented, highlighting their respective advantages and limitations in capturing spacetime curvature effects. Similar investigations have been carried out in alternative geometries. For instance, Rahaman et al. \cite{rahaman2023deflection} studied the deflection of massive particles around wormholes in Einstein–Kalb–Ramond spacetime using the Rindler–Ishak method, accompanied by a comprehensive analysis of the resulting image structures. Also we investigated the shadow characteristics of black holes and provide a graphical representation of the shadow radius. The black hole shadow corresponds to the dark region in the observer’s sky caused by the capture of photons by the event horizon and the strong gravitational lensing in its vicinity. The size and shape of the shadow are determined by the spacetime geometry around the black hole and therefore provide a direct probe of strong-field gravity and the underlying gravitational theory \cite{synge1966escape,bardeen1973timelike,event2019first}

The study of gravitational deflection of massive particles offers deep insights into the geometry of spacetime and the nature of compact astrophysical objects. Parallel efforts in this direction include analyses of massive particle deflection in wormhole geometries \cite{rahaman2023deflection} and in galactic halo regions influenced by dark matter distributions \cite{rahaman2025gravitational}. These studies further demonstrate the effectiveness of lensing based techniques in probing exotic spacetimes and uncovering subtle gravitational effects beyond standard scenarios. 

The paper is organized as follows. In Sec.~I, we present the motivation and background of the study. 
Sec.~II provides a brief overview of the Bocharova--Bronnikov--Melnikov--Bekenstein black hole solution. 
In Sec.~III, the deflection of massive particles is analyzed using the Rindler--Ishak method, while 
Sec.~IV is devoted to the Gauss--Bonnet approach and a comparison between the two methods. 
The strong gravitational lensing regime is investigated in Sec.~V. 
In Sec.~VI, we discuss the corresponding image analysis and observable lensing properties. 
The shadow cast by the black hole is studied in Sec.~VII. 
Finally, Sec.~VIII summarizes the main results and presents our conclusions.

\section{Bocharova-Bronnikov-Melnikov-Bekenstein black holes, a overview} \label{2}

The action for Einstein gravity conformally coupled to a scalar field is given by \cite{bocharova1970accurate,bekenstein1974exact}
\begin{equation}
S=\int d^{4}x\,\sqrt{-g}\left[
\frac{R}{2\kappa}
-\frac{1}{2}\nabla_{\mu}\Phi\,\nabla^{\mu}\Phi
-\frac{1}{12}R\Phi^{2}
\right],
\label{action}
\end{equation}
where $R$ is the Ricci scalar, $\Phi$ denotes the scalar field, $g$ is the determinant of the spacetime metric $g_{\mu\nu}$, and $\kappa$ is the Einstein gravitational constant.

An exact black hole solution of this theory is described by the Bocharova--Bronnikov--Melnikov--Bekenstein (BBMB) spacetime \cite{bocharova1970accurate,bekenstein1974exact} whose line element reads
\begin{equation}
ds^{2}
=-\left(1-\frac{M}{r}\right)^{2}dt^{2}
+\left(1-\frac{M}{r}\right)^{-2}dr^{2}
+r^{2}d\Omega^{2},
\label{bbmb_metric}
\end{equation}
where $M$ represents the total mass of the black hole and $d\Omega^{2}$ denotes the metric on the unit two sphere.

The event horizon of the BBMB black hole is located at
\begin{equation}
r_{H}=M,
\end{equation}
which is half the Schwarzschild radius. Although the metric \eqref{bbmb_metric} is formally identical to that of an extremal Reissner--Nordström black hole, the underlying matter content is fundamentally different. In particular, the geometry is supported by a conformally coupled scalar field of the form
\begin{equation}
\Phi=\sqrt{\frac{6}{\kappa}}\,
\frac{M}{r-M},
\label{scalar_field}
\end{equation}
which diverges at the horizon, indicating the presence of a scalar field singularity at $r=r_{H}$.

\section{Deflection of massive particle using Rindler-Ishak(RI) method} \label{3}

The deflection of a massive test particle in a curved spacetime can be analyzed using the Jacobi metric which is constructed from the background spacetime geometry. Since the derivation of the Jacobi metric has been extensively discussed in the literature \cite{hossain2024gravitational,rahaman2023deflection,rahaman2025gravitational,rahaman2025gravitational_mono,rahaman2025deflection}, we directly present its explicit form for the metric under consideration:
\begin{equation}
ds^{2} = \left(E^{2} - m^{2} A(r)\right)
\left(
\frac{B(r)}{A(r)}\, dr^{2}
+ \frac{C(r)}{A(r)}\, d\phi^{2}
\right),
\label{eq:JacobiMetric}
\end{equation}
where the metric functions are defined as
\begin{equation}
A(r) = \left(1-\frac{M}{r}\right)^{2}, \qquad
B(r) = \left(1-\frac{M}{r}\right)^{-2}, \qquad
C(r) = r^{2}.
\end{equation}

We consider a particle of rest mass $m$ moving along a timelike geodesic with asymptotic velocity $v$. The particle approaches the gravitational source up to a minimum distance $b$ (the impact parameter) and then escapes toward a distant observer. The conserved energy of the particle is given by

\begin{equation}
E = \frac{m}{\sqrt{1 - v^{2}}} \qquad (assuming ~c=1),
\label{eq:Energy}
\end{equation}

Substituting Eq.~\eqref{eq:Energy} into Eq.~\eqref{eq:JacobiMetric}, the Jacobi metric becomes
\begin{equation}
ds^{2}
= m^{2}
\left(
\frac{1}{1 - v^{2}} - A(r)
\right)
\left(
\frac{B(r)}{A(r)}\, dr^{2}
+ \frac{C(r)}{A(r)}\, d\phi^{2}
\right).
\label{eq:JacobiMetricVelocity}
\end{equation}

Restricting the motion to the equatorial plane $\theta = \frac{\pi}{2}$ and employing the Jacobi metric formalism~\cite{duenas2023jacobi,pin1975curvature}, the equation governing the particle trajectory can be written in terms of the inverse radial variable $U = \frac{1}{r}$ as
\begin{equation}
\frac{d^{2}U}{d\phi^{2}} + U = F(U),
\label{eq:OrbitEq}
\end{equation}
where the function $F(U)$ is defined by
\begin{equation}
F(U) = U + \frac{1}{2}\frac{df(U)}{dU}.
\end{equation}

The auxiliary function $f(U)$ follows from the first integral of motion and takes the form
\begin{equation}
\left( \frac{dU}{d\phi} \right)^{2}
=
\frac{C^{2} U^{4}}{A B}
\left[
\frac{1}{v^{2} b^{2}}
-
A
\left(
\frac{1 - v^{2}}{v^{2} b^{2}}
+
\frac{1}{C}
\right)
\right]
\equiv f(U).
\label{eq:fU}
\end{equation}

The impact parameter $b$ is related to the conserved angular momentum $L$ of the particle through
\begin{equation}
b = \frac{L}{\sqrt{E^{2} - m^{2}}}
= \frac{L}{m v \gamma},
\qquad
\gamma = (1 - v^{2})^{-1/2}.
\label{eq:ImpactParameter}
\end{equation}

In the limit $v \rightarrow 1$, the above expressions smoothly reduce to the corresponding null geodesic equations.\\

Solving the trajecctory equation \eqref{eq:fU}, we obtain 

\begin{equation}
    U= \frac{b}{\sin(\phi)}-\frac{M}{b^2v^2}\sin(\phi)+(-\frac{M}{b^2}-\frac{M}{b^2v^2}+\frac{M^2\phi}{4b^3}+\frac{M^2\phi}{2b^3v^2})\cos(\phi)+\frac{M}{b^2}\cos^2(\phi)-\frac{M^2}{4b^3}\sin(\phi)\cos^2(\phi)+\frac{M}{b^2v^2}.
\end{equation}

\begin{figure}[hbt!]
\includegraphics[scale=0.55]{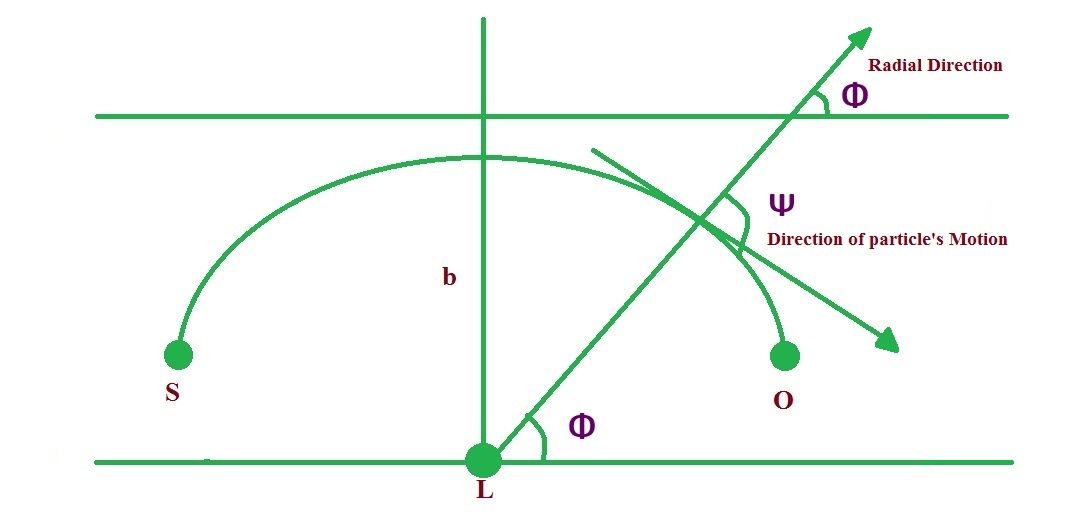}
\caption{A schematic illustration of the orbital trajectory of a massive particle in the weak field limit, where the impact parameter $b$ is approximately equal to the distance of closest approach.
 } \label{RI-figure}
\end{figure}
Following Refs.~\cite{hossain2024gravitational,rahaman2023deflection,rahaman2025gravitational,rahaman2025gravitational_mono,rahaman2025deflection}, we directly employ the geometric relation illustrated in Fig.~\ref{RI-figure}, which defines the angle $\psi$ between two spatial vectors as
\begin{equation}
\cos \psi
=
\frac{g_{ij} x^{i} y^{j}}
{\sqrt{g_{ij} x^{i} x^{j}}\,
 \sqrt{g_{ij} y^{i} y^{j}}} ,
\label{eq:cospsi}
\end{equation}
where $g_{ij}$ denote the  components of the metric.

Restricting the equatorial plane $\theta = \frac{\pi}{2}$, the tangent vectors along the photon (or particle) trajectory and the radial directions are chosen as $x^{i} = (\gamma,\,1)\, d\phi, ~~ y^{i} = (1,\,0)\, dr $
with $\gamma = \frac{dr}{d\phi}.$

Substituting these expressions into Eq.~\eqref{eq:cospsi}, we obtain

\begin{equation}
\tan \psi
=
\frac{\sqrt{g_{\phi\phi}/g_{rr}}}{|\gamma|} .
\label{eq:tanpsi}
\end{equation}

As shown schematically in Fig.~\ref{RI-figure}, the angle $\psi$ corresponds to the deflection measured on one side of the trajectory. Therefore, the total deflection angle, accounting for both sides of the orbit is given by
\begin{equation}
\alpha_{\rm RI}
=
2\psi(\phi) - 2\phi .
\label{eq:TotalDeflection}
\end{equation}

Hence, $\alpha^{\rm RI}$ represents the overall deflection angle within the Rindler--Ishak formalism. By combining Eq.~\eqref{eq:TotalDeflection} with the trajectory equation and Eqs.~\eqref{eq:cospsi}--\eqref{eq:tanpsi}, we obtain the total deflection angle for a massive test particle.

\begin{equation}
\alpha^{RI}= 2\arctan\left(\frac{\sqrt{1-2MU+M^2U^2}}{U|-\frac{1}{U^2}\frac{dU}{d\phi}|}-2\phi\right).\label{RI-da}
\end{equation}

\begin{figure}[hbt!]
\includegraphics[scale=0.3]{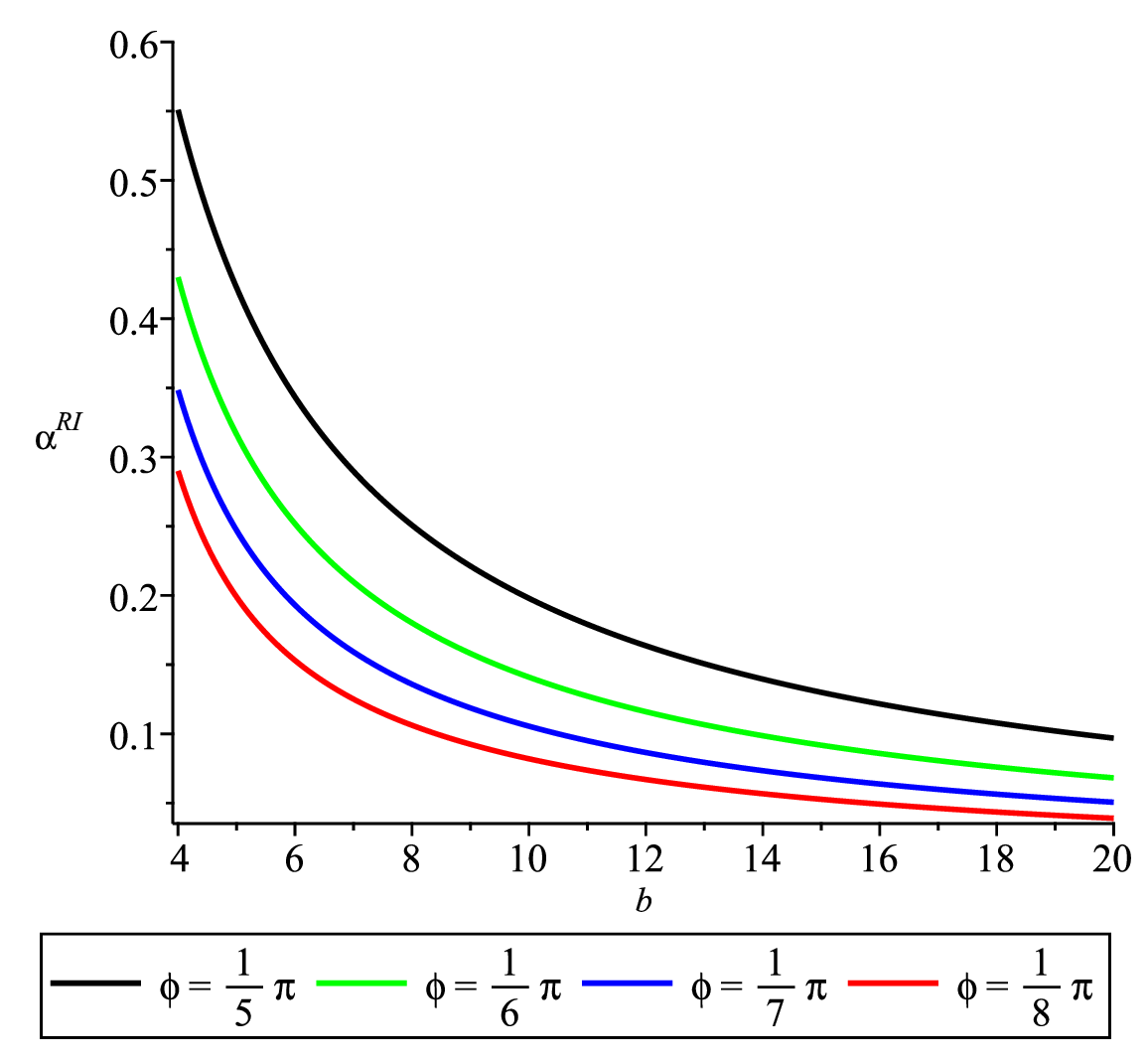}
\includegraphics[scale=0.3]{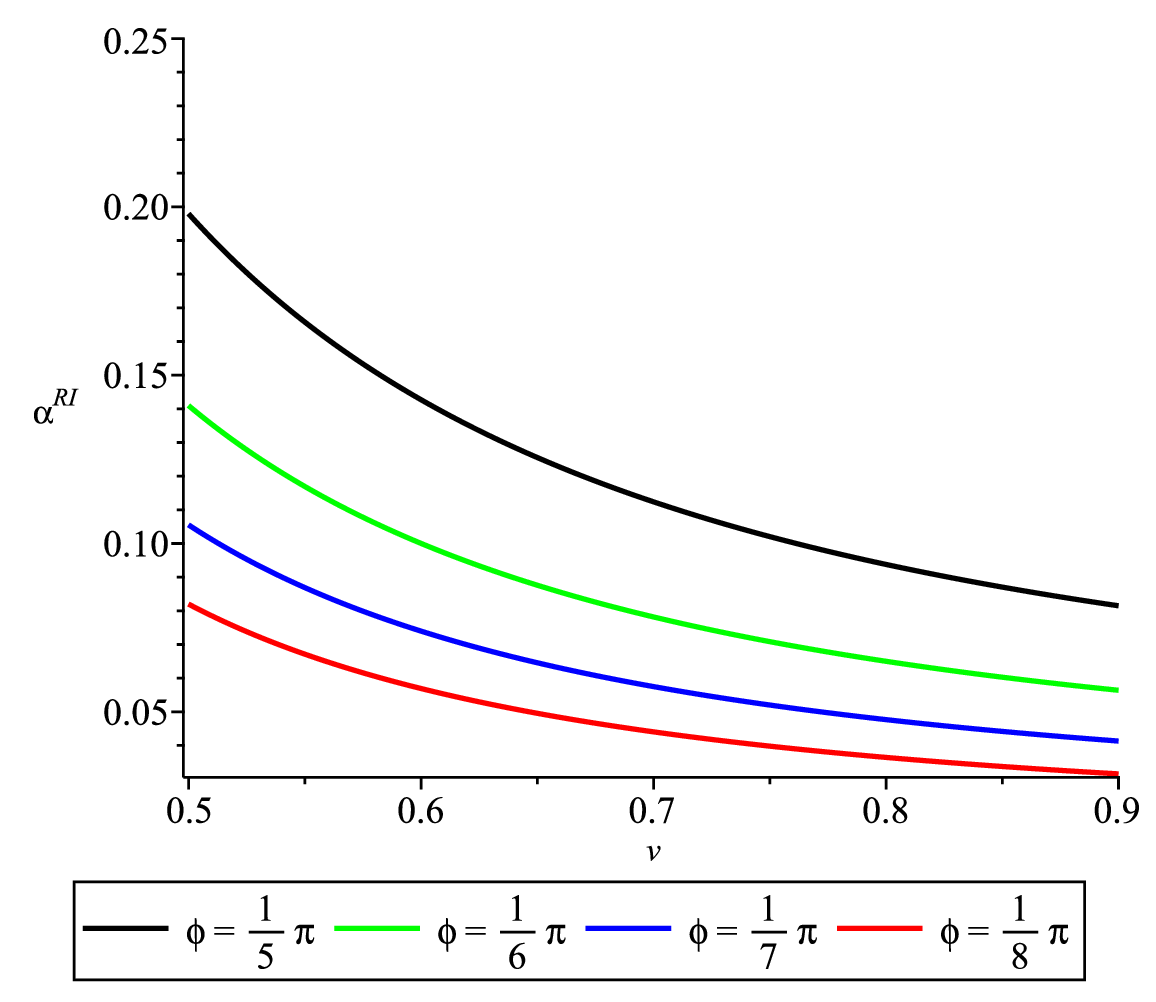}
\includegraphics[scale=0.3]{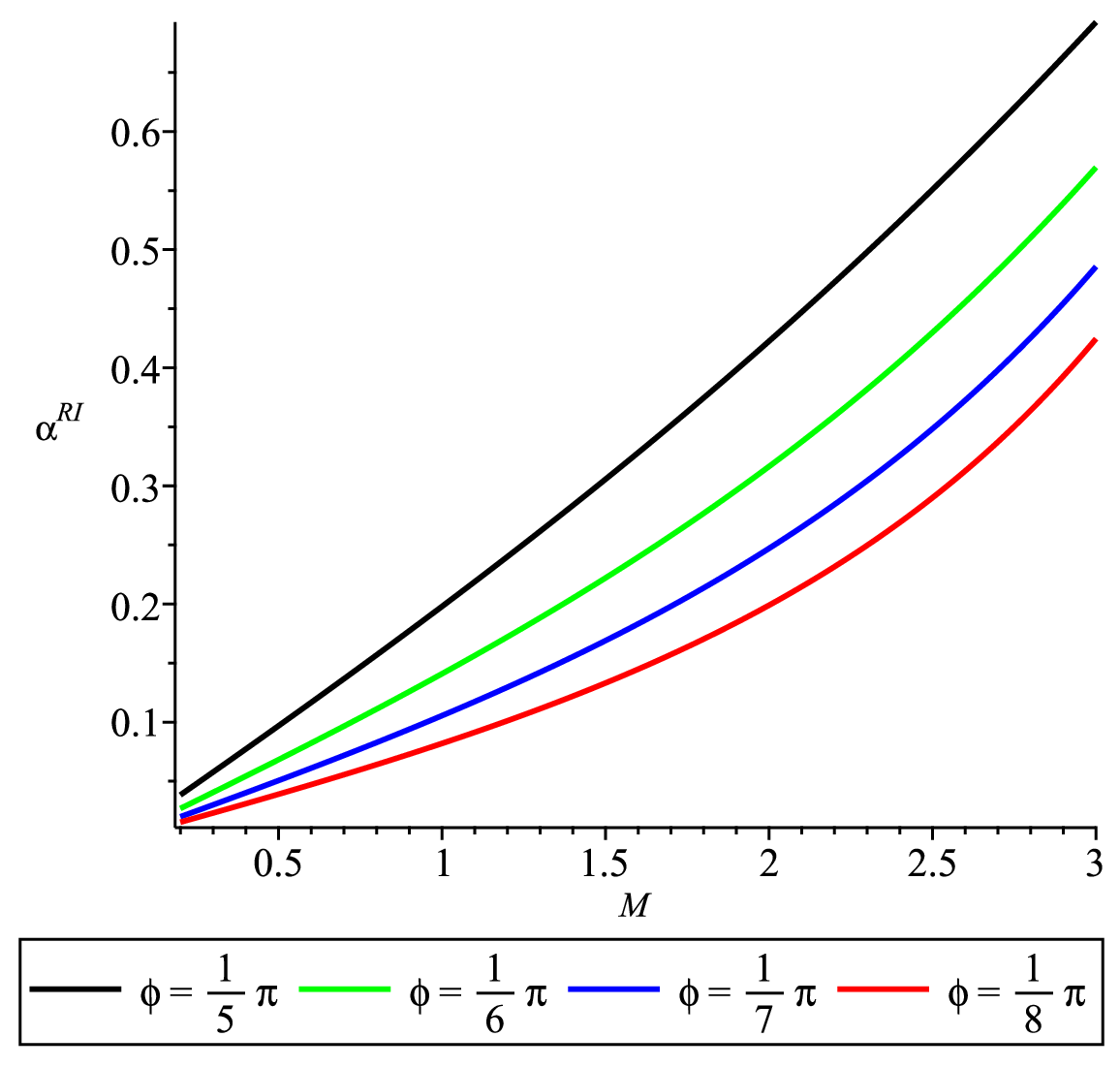}
\caption{ Rindler-Ishak method: (Left) the deflection angle $\alpha^{RI}$ are plotted  w.r.t impact parameter $b$   for different value of $\phi$ and taking ${ M=1, v=0.5} $. (Middle) The deflection angle  $\alpha^{RI}$ are plotted  w.r.t velocity $v$  for different value of $\phi$ and taking $ { M=1, b=10 }$. (Right) The deflection angle  $\alpha^{RI}$ are plotted  w.r.t black hole's mass $M$  for different value of $\phi$ and taking ${v=0.5, b=10}$.} \label{RI-plot}
\end{figure}

\section{ Deflection of massive particle using Gauss-Bonnet (GB) method} \label{4}

\begin{figure} [hbt!]
\centering
	\includegraphics[width=8cm]{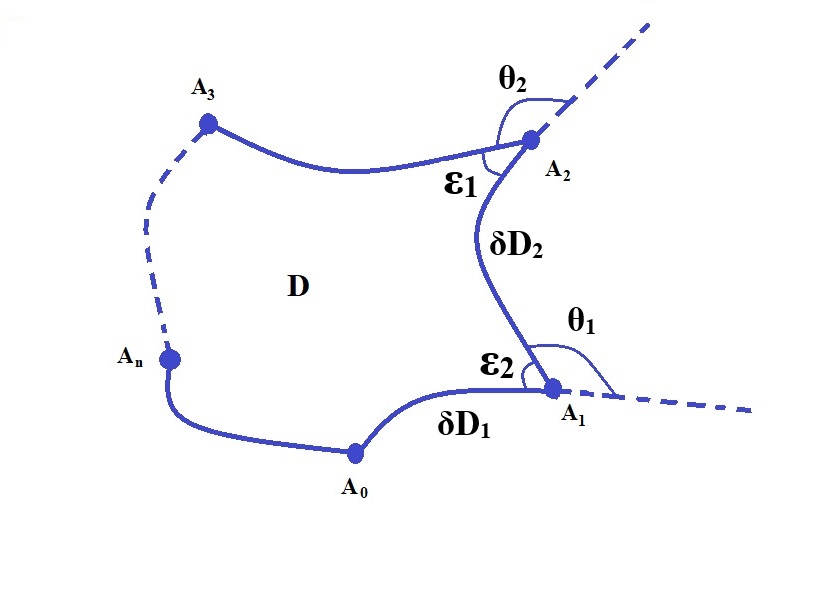}
\includegraphics[width=8cm]{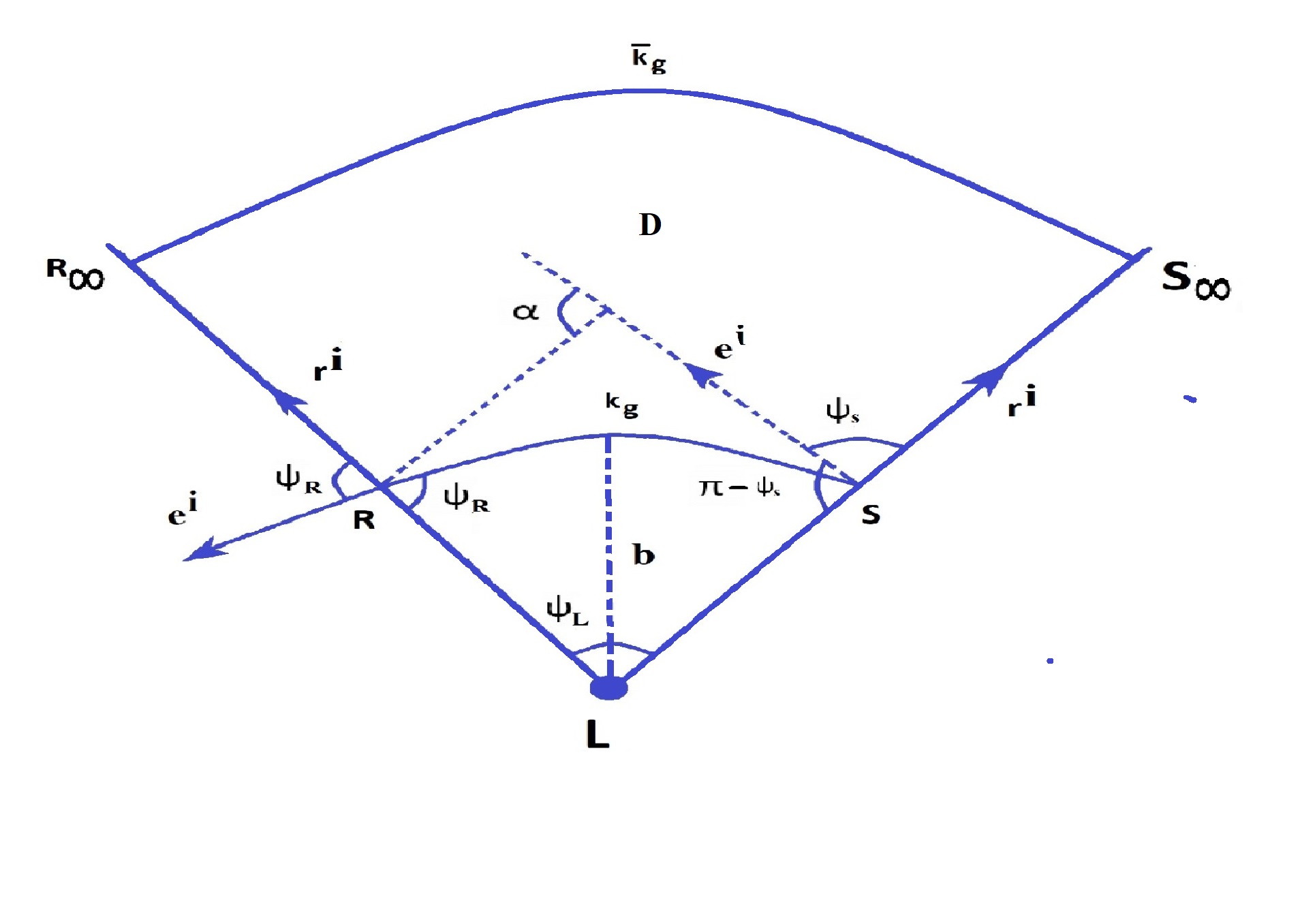}
	\caption{
Left panel: Schematic illustration of the Gauss--Bonnet (GB) theorem. 
The boundary of the polygonal domain $D$ is given by 
$\partial D = \bigcup_i \partial D_i$. 
At the $i$th vertex, the exterior (jump) angle $\theta_i$ and the corresponding 
interior angle $\varepsilon_i$ are measured with positive orientation.
Right panel: Graphical representation of the Gauss--Bonnet theorem 
within the Riemann--Jacobi geometric framework.
}
 \label{GB-figure}
\end{figure}

Within the Gauss--Bonnet framework, the deflection angle of massive particles propagating in an asymptotically Euclidean spacetime can be evaluated by integrating the Gaussian curvature over the  manifold ~\cite{hossain2024gravitational,rahaman2023deflection,rahaman2025gravitational,rahaman2025gravitational_mono,rahaman2025deflection}. The total deflection angle is given by
\begin{equation}
\alpha
= - \int_{0}^{\pi} \int_{r_{0}}^{\infty}
K \sqrt{\det J}\, dr\, d\phi ,
\label{eq:GB_deflection}
\end{equation}
where $K$ denotes the Gaussian curvature and $J$ represents the Jacobi metric induced on the two-dimensional  surface.

To obtain approximate expressions for the deflection angle, we employ perturbative expansions of the particle trajectory. At zeroth order, the unperturbed trajectory is given by
\begin{equation}
r_{0} = \frac{b}{\sin\phi}, \qquad 0 \leq \phi \leq \pi ,
\end{equation}
where $b$ is the impact parameter. Substituting this trajectory into Eq.~\eqref{eq:GB_deflection}, the first-order approximation of the deflection angle becomes

\begin{equation}
\alpha^{(1)}
\simeq
- \int_{0}^{\pi} \int_{b/\sin\phi}^{\infty}
K \sqrt{\det J}\, dr\, d\phi .
\label{eq:first_order_deflection}
\end{equation}

To improve the accuracy, we next incorporate the first-order approximation to the trajectory,
\begin{equation}
r = \frac{b}{\sin\phi} + r_{1},
\end{equation}
and extend the integration range of the angular coordinate to
$0 \leq \phi \leq \pi + \alpha^{(1)}$. The second-order approximation to the deflection angle is then expressed as
\begin{equation}
\alpha^{(2)}
\simeq
- \int_{0}^{\pi + \alpha^{(1)}} 
\int_{b/\sin\phi + r_{1}}^{\infty}
K \sqrt{\det J}\, dr\, d\phi .
\label{eq:second_order_deflection}
\end{equation}

Equations~\eqref{eq:first_order_deflection} and~\eqref{eq:second_order_deflection} yield the first-order and second-order approximations to the deflection angle of massive particles, respectively.

\begin{multline}
\alpha^{(1)} =\left(-\frac{M}{b}-\frac{2M^3}{v^2b^3}-\frac{M}{v^2b}+\frac{14M^3}{3v^4b^3}-\frac{8M^3}{3v^6b^3}\right)\cos(\phi)+\left(-\frac{M^2}{v^2b^2}+\frac{M^2}{v^4b^2}\right)\sin(\phi)\cos(\phi)\\
+\left(-\frac{M^3}{v^2b^3}
+\frac{7M^3}{3v^4b^3}-\frac{4M^3}{3v^6b^3}\right)\sin^2(\phi)\cos(\phi)+\left(\frac{M}{b}+\frac{M^2\phi}{v^2b^2}+\frac{2M^3}{v^2b^3}+\frac{M}{v^2b}-\frac{14M^3}{3v^4b^3}-\frac{M^2\phi}{v^4b^2}+\frac{8M^3}{3v^6b^3}\right),\label{GB-da1}
\end{multline}

and 

\begin{multline}
\alpha^{(2)} =-\frac{1}{6v^6U^2b^3} \Bigl( (6M^2U^2v^4-14M^2U^2v^2-8MUv^4+2v^6+8M^2U^2+8MUv^2+2v^4)\cos(\phi+\alpha^{(1)})\sin^2(\phi+\alpha^{(1)})\\
+(6MU^2bv^4-3Ubv^6-6MU^2bv^2-3Ubv^4)\cos(\phi+\alpha^{(1)})\sin(\phi+\alpha^{(1)})+(6U^2v^6b^2+6U^2v^4b^2+12M^2U^2v^4\\
-28M^2U^2v^2-16MUv^4+4v^6+16M^2U^2+MUv^2+4v^4)\cos(\phi+\alpha^{(1)})+(-6U^2v^6b^2-6U^2\alpha^{(1)}) bmv^4+3\alpha^{(1)} Ubv^6\\
+ 6M U^2b\phi v^2 +3U\alpha^{(1)} bv^4 + 6MU^2\phi bv^2 + 3Ub\phi v^4 + 28 M^2U^2v^2 + 16MUv^4 - 4v^6 - 16M^2U^2- 16MUv^2 - 4v^4 \Bigl)  . \label{GB-da2}
\end{multline}

\begin{figure}[hbt!]
\centering
\includegraphics[scale=0.3]{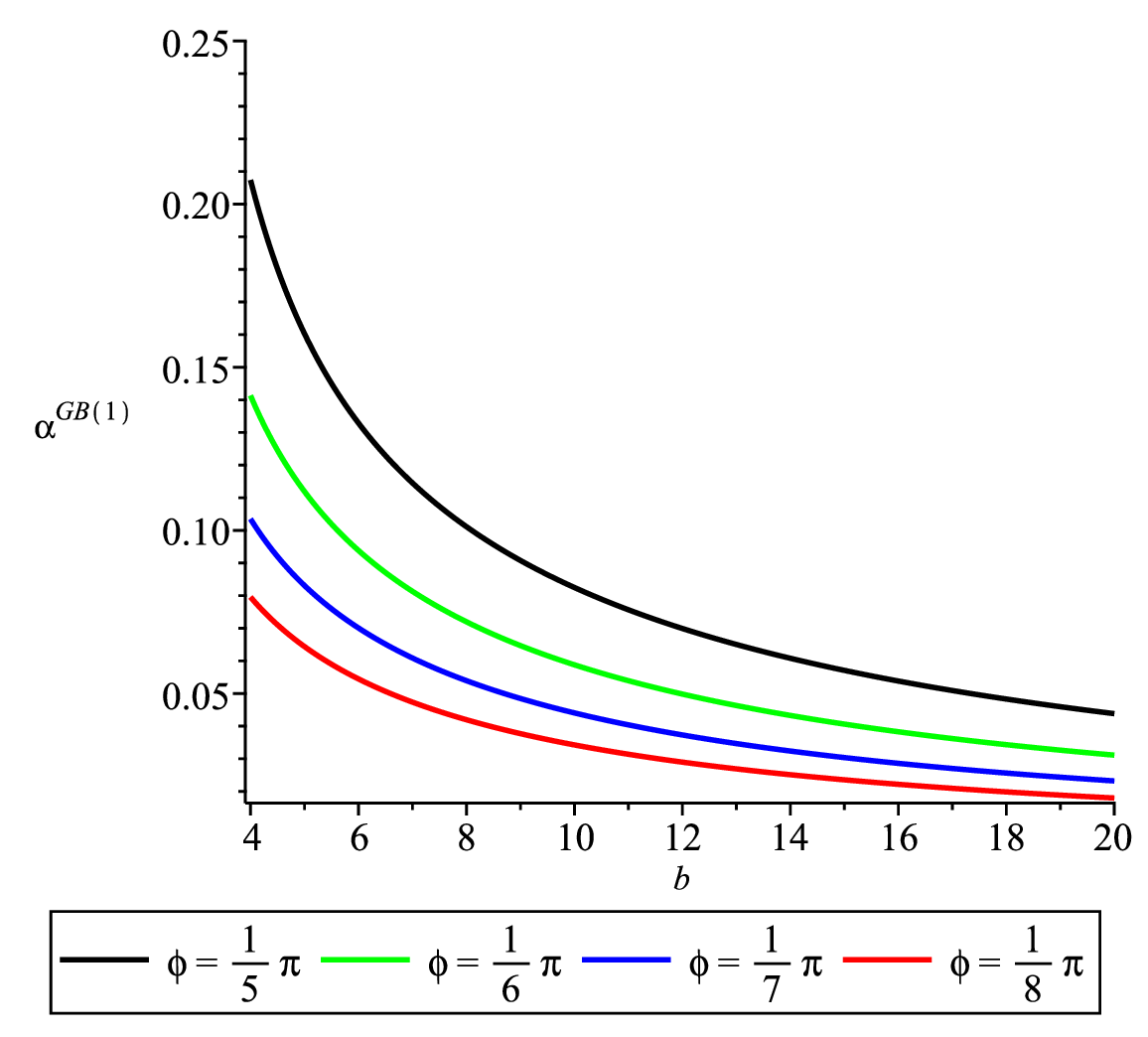}
\includegraphics[scale=0.3]{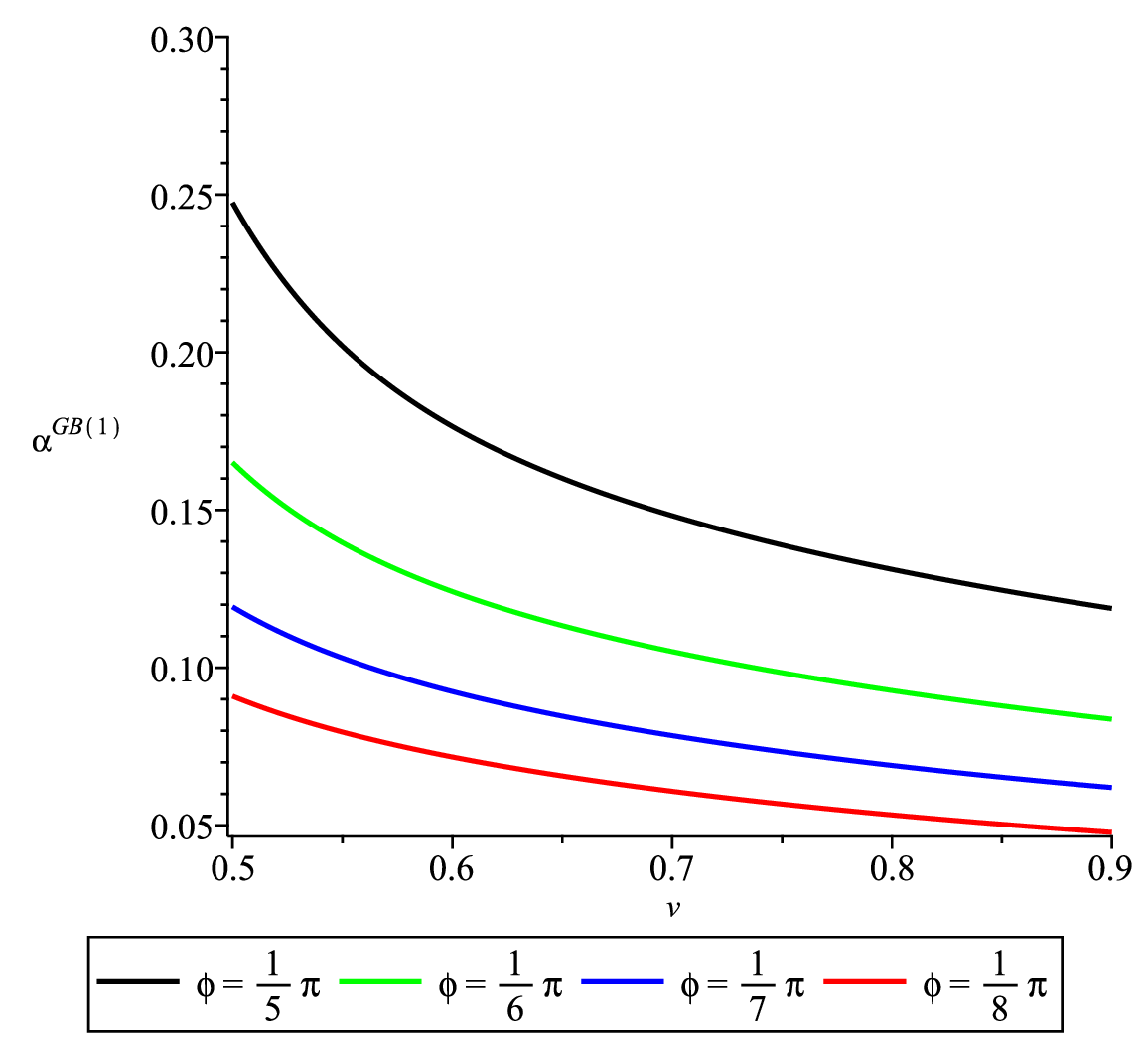}
\includegraphics[scale=0.3]{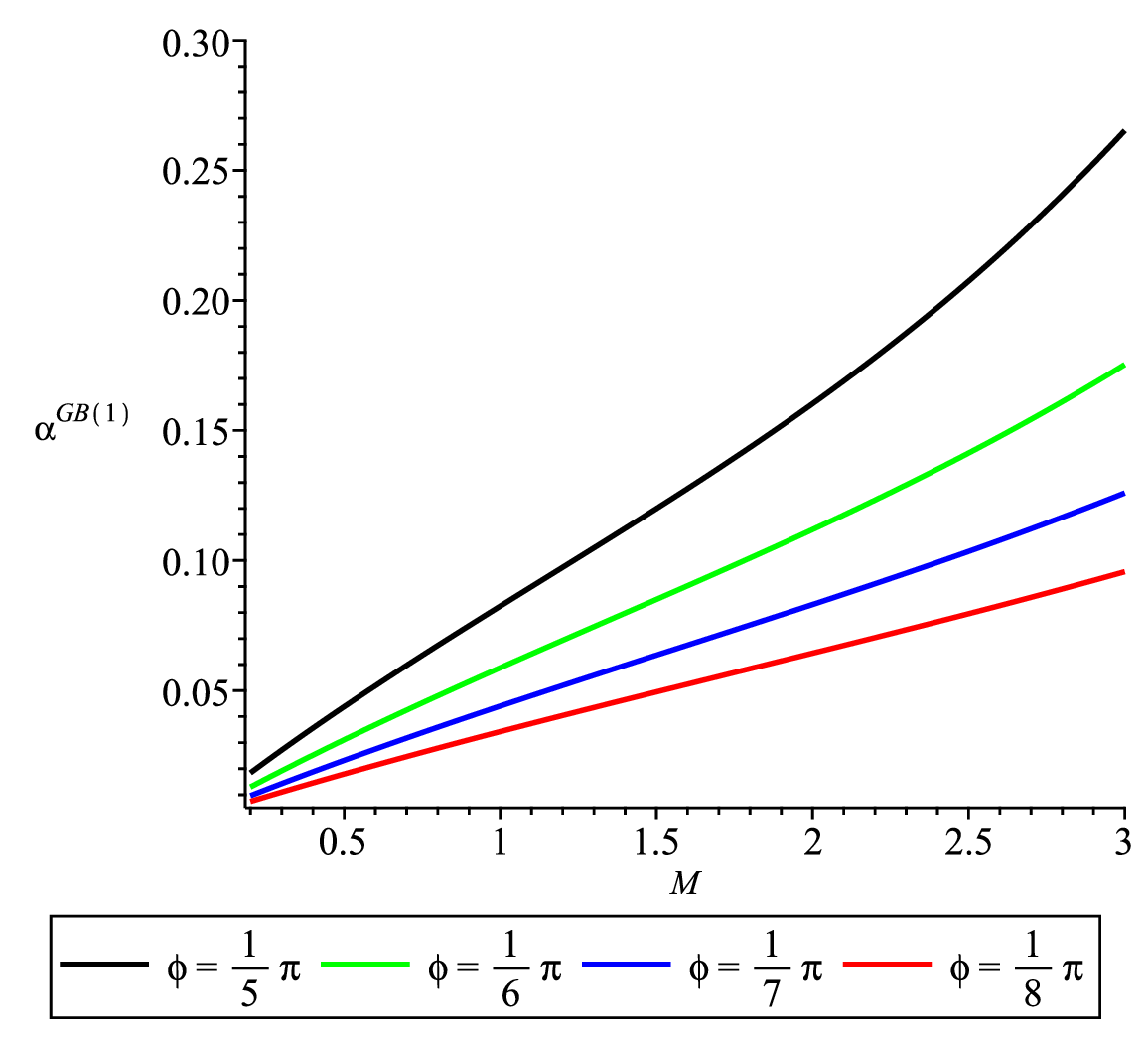}
	\caption {Gauss-Bonnet method with first approximation: (Left) the deflection angles $\alpha^{GB(1)}$ are plotted w.r.t impact parameter $b$   for different values of $\phi$ and taking ${ M=1, v=0.5} $. (Middle) The deflection angle  $\alpha^{GB(1)}$ are plotted  w.r.t velocity $v$  for different value of $\phi$ and taking $ { M=1, b=10 }$. (Right) The deflection angle  $\alpha^{GB(1)}$ are plotted  w.r.t black hole's mass $M$  for different value of $\phi$ and taking ${v=0.5, b=10}$.} \label{GB-plot1}
    
\end{figure}
\begin{figure}[hbt!]
\centering
\includegraphics[scale=0.3]{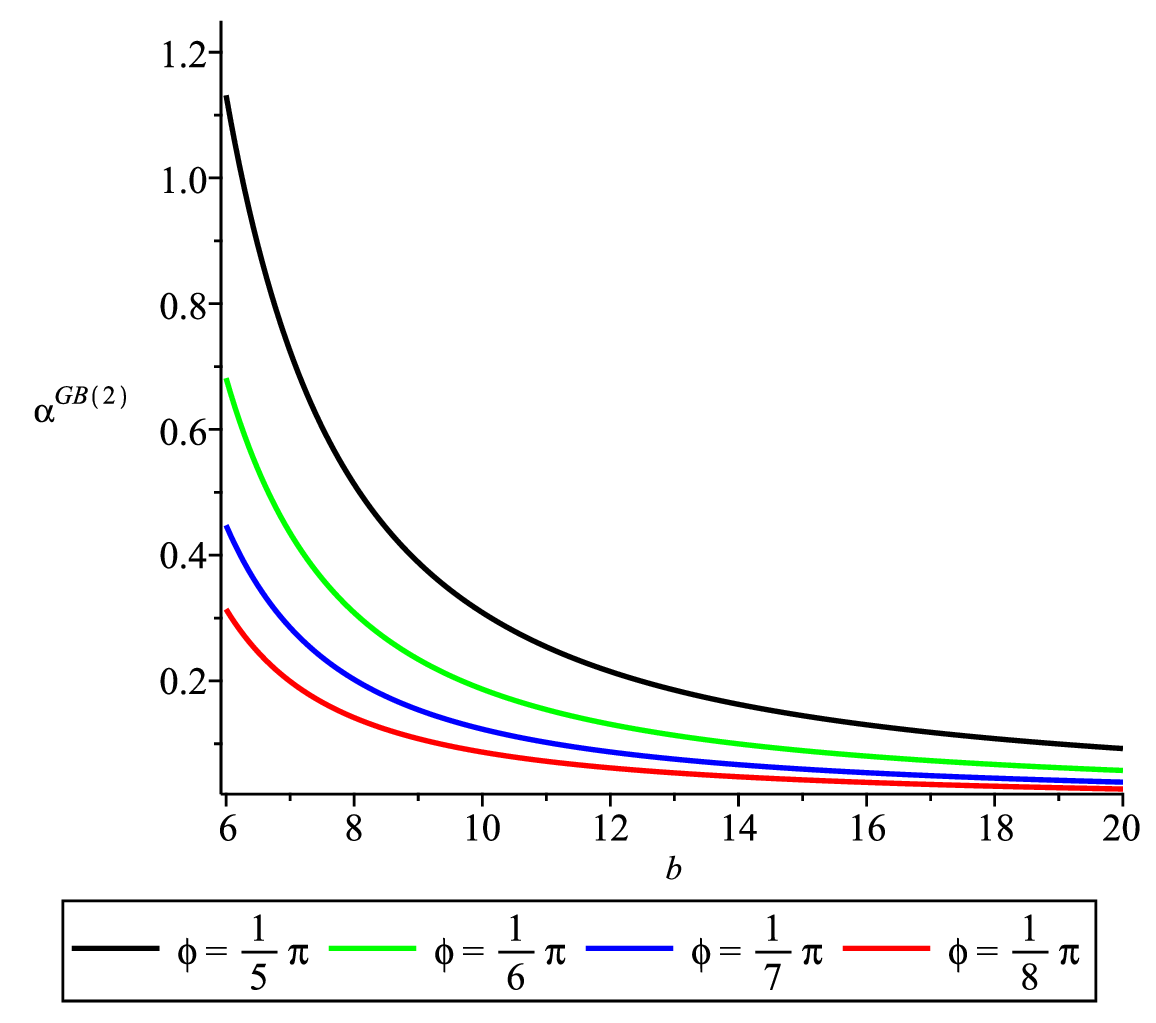}
\includegraphics[scale=0.3]{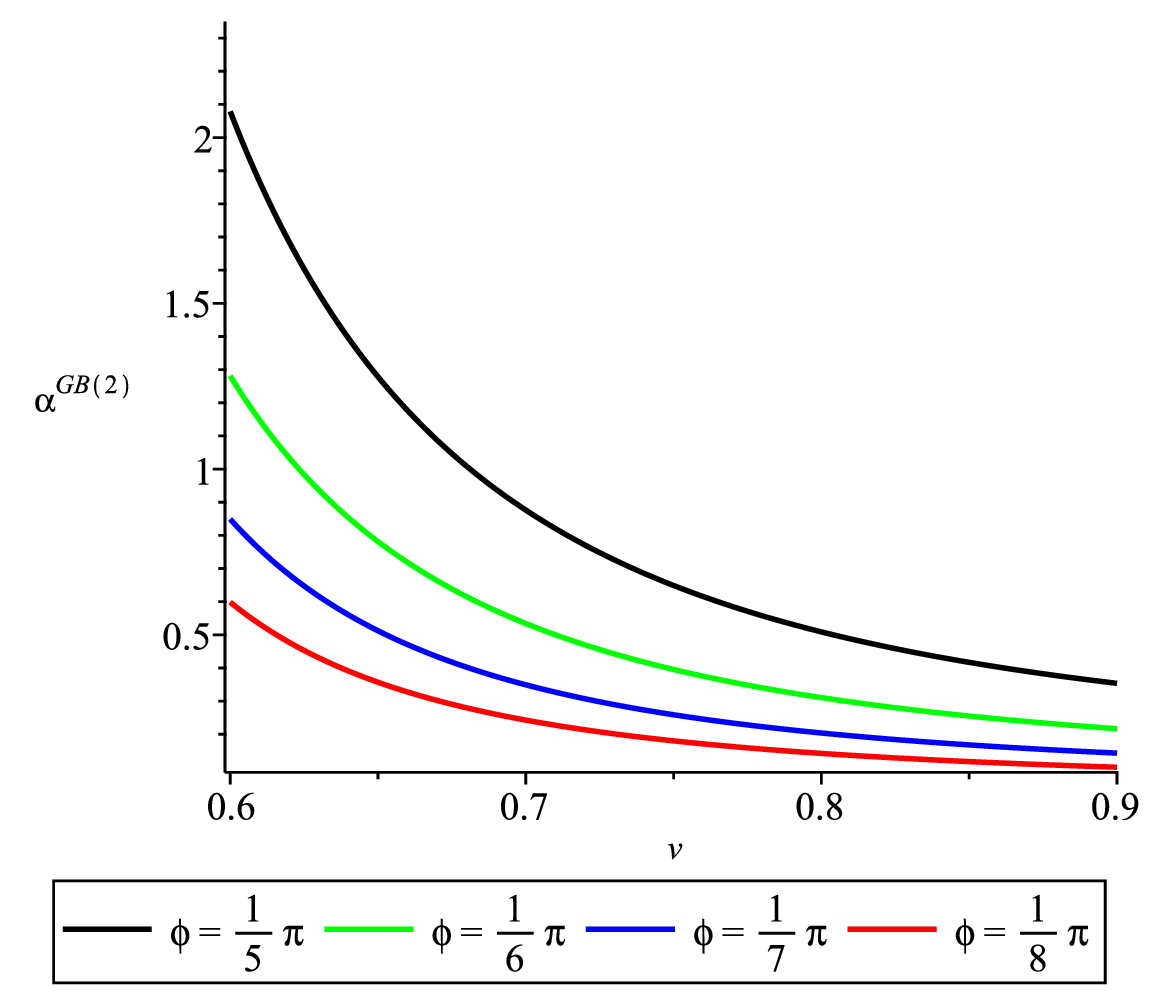}
\includegraphics[scale=0.3]{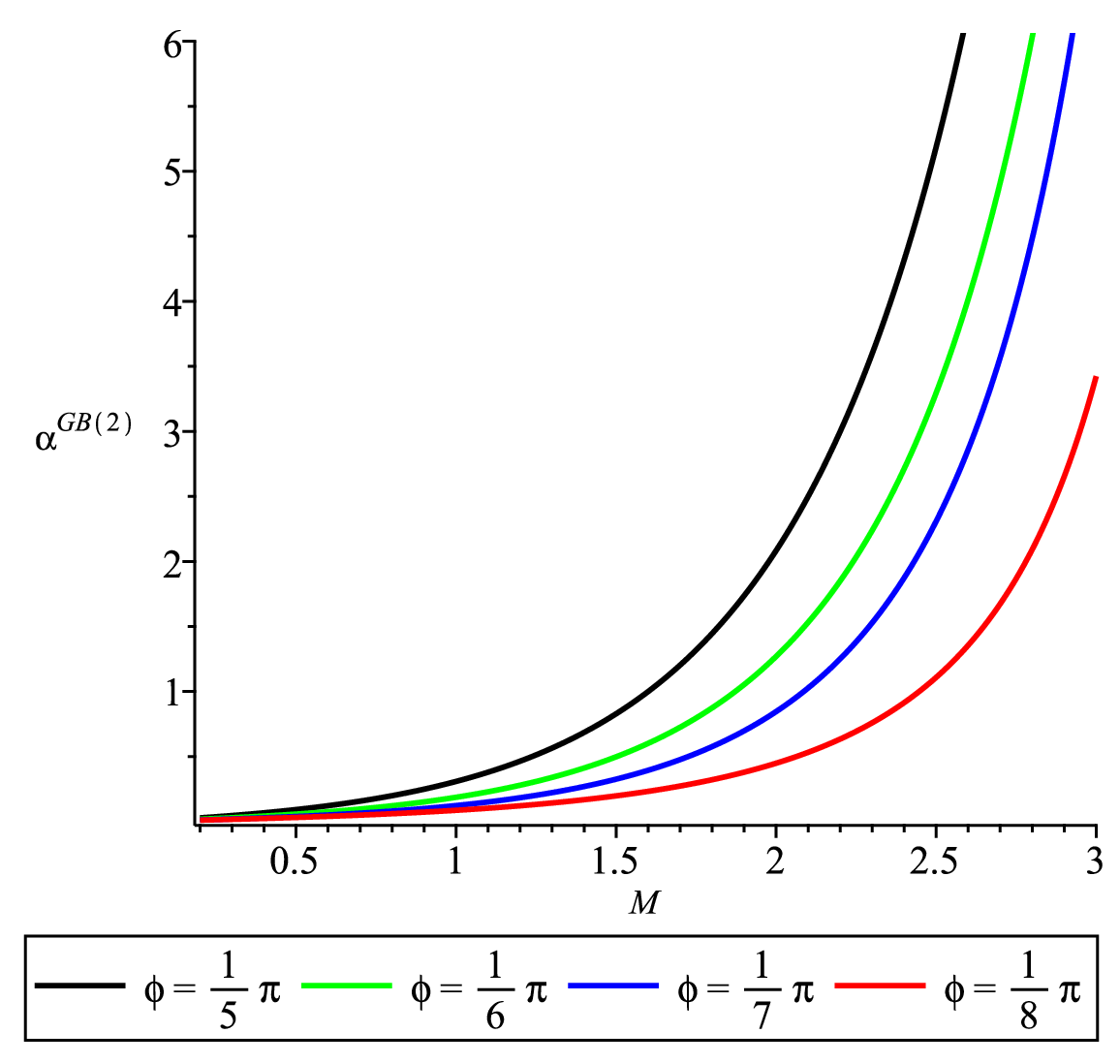}
	\caption {  Gauss-Bonnet method with second approximation: (Left) the deflection angles $\alpha^{GB(2)}$ are plotted w.r.t impact parameter $b$   for different values of $\phi$ and taking ${ M=1, v=0.5} $. (Middle) The deflection angle  $\alpha^{GB(2)}$ are plotted  w.r.t velocity $v$  for different value of $\phi$ and taking $ { M=1, b=10 }$. (Right) The deflection angle  $\alpha^{GB(2)}$ are plotted  w.r.t black hole's mass $M$  for different value of $\phi$ and taking ${v=0.5, b=10}$.} \label{GB-plot2} \label{GB-plot2}
\end{figure}

\section{strong lensing}

Gravitational lensing provides a powerful framework for identifying distinctive lensing signatures of black holes. In this work, we follow the approach originally introduced by Virbhadra \textit{et al.}~\cite{virbhadra1998role} to analyze the deflection of light in the spacetime of a BBMB black hole. To this end, the metric functions appearing in Eq.~\eqref{bbmb_metric} are expressed explicitly as
\begin{align}
A(r) &:= \left(1 - \frac{2M}{r} + \frac{M^{2}}{r^{2}}\right), \label{eq:Ar} \\
B(r) &:= \left(1 - \frac{2M}{r} + \frac{M^{2}}{r^{2}}\right)^{-1}, \label{eq:Br} \\
C(r) &:= r^{2}. \label{eq:Cr}
\end{align}

Following Refs.~\cite{virbhadra2000schwarzschild,virbhadra1998role}, in a static and spherically symmetric spacetime the photon sphere is defined as a timelike hypersurface located at $r = r_{\rm M}$, where the gravitational deflection angle diverges as the radius of closest approach $r_{0}$ approaches to $r_{\rm M}$. For a general static spherically symmetric metric, the photon sphere condition is obtained from Eq.~\eqref{bbmb_metric} as
\begin{equation}
\frac{C'(r)}{C(r)} - \frac{A'(r)}{A(r)}
= \frac{4M - 2r}{r(M - r)} = 0,
\label{eq:PhotonSphereCond}
\end{equation}
which yields
\begin{equation}
r_{\rm M} := 2M.
\label{r-M}
\end{equation}

The photon sphere plays a central role in gravitational lensing as it corresponds to the unstable circular photon orbit where light can spiral indefinitely and the deflection angle becomes unbounded. Using the conservation of angular momentum~\cite{virbhadra2008time}, the impact parameter $u$ is related to the closest approach distance $r_{0}$ by
\begin{equation}
u = \sqrt{\frac{C(r_{0})}{A(r_{0})}}.
\label{eq:ImpactParameter}
\end{equation}

The deflection angle of light can then be evaluated from the null geodesic equation as
\begin{equation}
\alpha(r_{0}) = I(r_{0}) - \pi,
\label{eq:DeflectionAngle}
\end{equation}
where the integral $I(r_{0})$ is given by
\begin{equation}
I(r_{0}) =
\int_{r_{0}}^{\infty}
\frac{2\sqrt{B(r)}\,dr}
{\sqrt{C(r)}
\sqrt{\dfrac{C(r)A(r_{0})}{C(r_{0})A(r)} - \frac{C(r)}{C(r_0)}}}.
\label{eq:DeflectionIntegral}
\end{equation}

Here, we denote $A(r_{0}) = A_{0}$, $B(r_{0}) = B_{0}$, and $C(r_{0}) = C_{0}$. To facilitate further analytical treatment, we introduce a new dimensionless parameter $y$ together with $y_{0} = y(r_{0})$ defined in terms of the radial coordinate $r$ and an auxiliary variable $z$ following the prescription of Ref.~\cite{virbhadra2008time}.

\begin{equation}
    y:=A(r)=\left(1-\frac{2M}{r}+\frac{M^2}{r^2}\right),
\end{equation}

and
\begin{equation}
    z:=\frac{y-y_0}{1-y_0},
\end{equation}

which states

\begin{equation}
r = \frac{(r_0 + \sqrt{-M^2 z + 2M r_0 z + M^2 - 2M r_0 + r_0^2}) r_0}{M z - 2 r_0 z - M + 2 r_0}.
\end{equation}

Consequently, we may use the new variable $z$ in the metric coefficients in place of the previous variable $r$ as

\begin{equation}
    A(z,r_0)=1 - \frac{2m (M z - 2r_0 z - M + 2r_0)}{(r_0 + \sqrt{-M^2 z + 2M r_0 z + M^2 - 2M r_0 + r_0^2}) r_0} 
+ \frac{m^2 (M z - 2r_0 z - M + 2r_0)^2}{(r_0 + \sqrt{-M^2 z + 2M r_0 z + M^2 - 2M r_0 + r_0^2})^2 r_0^2},
\end{equation}

\begin{equation}
     B(z,r_0)=\left(
1 - \frac{2m (M z - 2r_0 z - M + 2r_0)}{(r_0 + \sqrt{-M^2 z + 2M r_0 z + M^2 - 2M r_0 + r_0^2}) r_0} 
+ \frac{m^2 (M z - 2r_0 z - M + 2r_0)^2}{(r_0 + \sqrt{-M^2 z + 2M r_0 z + M^2 - 2M r_0 + r_0^2})^2 r_0^2}\right)^{-1},
\end{equation}

\begin{equation}
   C(z,r_0)=\left(
\frac{(r_0 + \sqrt{-M^2 z + 2M r_0 z + M^2 - 2M r_0 + r_0^2}) r_0}{M z - 2 r_0 z - M + 2 r_0}\right)^2 .
\end{equation}

The following is how we can determine the deflection angle of our black holes using Virbhadra's method \cite{virbhadra2000schwarzschild,virbhadra2009relativistic}.

\begin{equation} \label{SL-da-r0}
    \alpha(r_0)=-a\log \left(\frac{r_0}{r_M}-1\right)+b_R+b_D-\pi+O(r_0-r_M).
\end{equation}

We have calculated the coefficient $b_R$ from the regular part of the integral using numerical integration. The length of the expression prevents it from being added here.

The following are the lensing coefficients:

\begin{equation}
    a=\frac{\operatorname{csgn}(r_M) \left(\operatorname{csgn}(r_M) + 2\right) \sqrt{2} \operatorname{csgn}(r_M^2)}
{(2 \operatorname{csgn}(r_M) + 1) r_M^2},
\end{equation}

\begin{equation}
    b_D=
\frac{\operatorname{csgn}(r_M) \left(\operatorname{csgn}(r_M) + 2\right) \sqrt{2} \operatorname{csgn}(r_M^2) \ln(3)}
{(2 \operatorname{csgn}(r_M) + 1) r_M^2},
\end{equation}

and
\begin{equation}
    b=b_D+b_R-\pi .
\end{equation}

\begin{figure}[h]
\includegraphics[width=8.5cm]{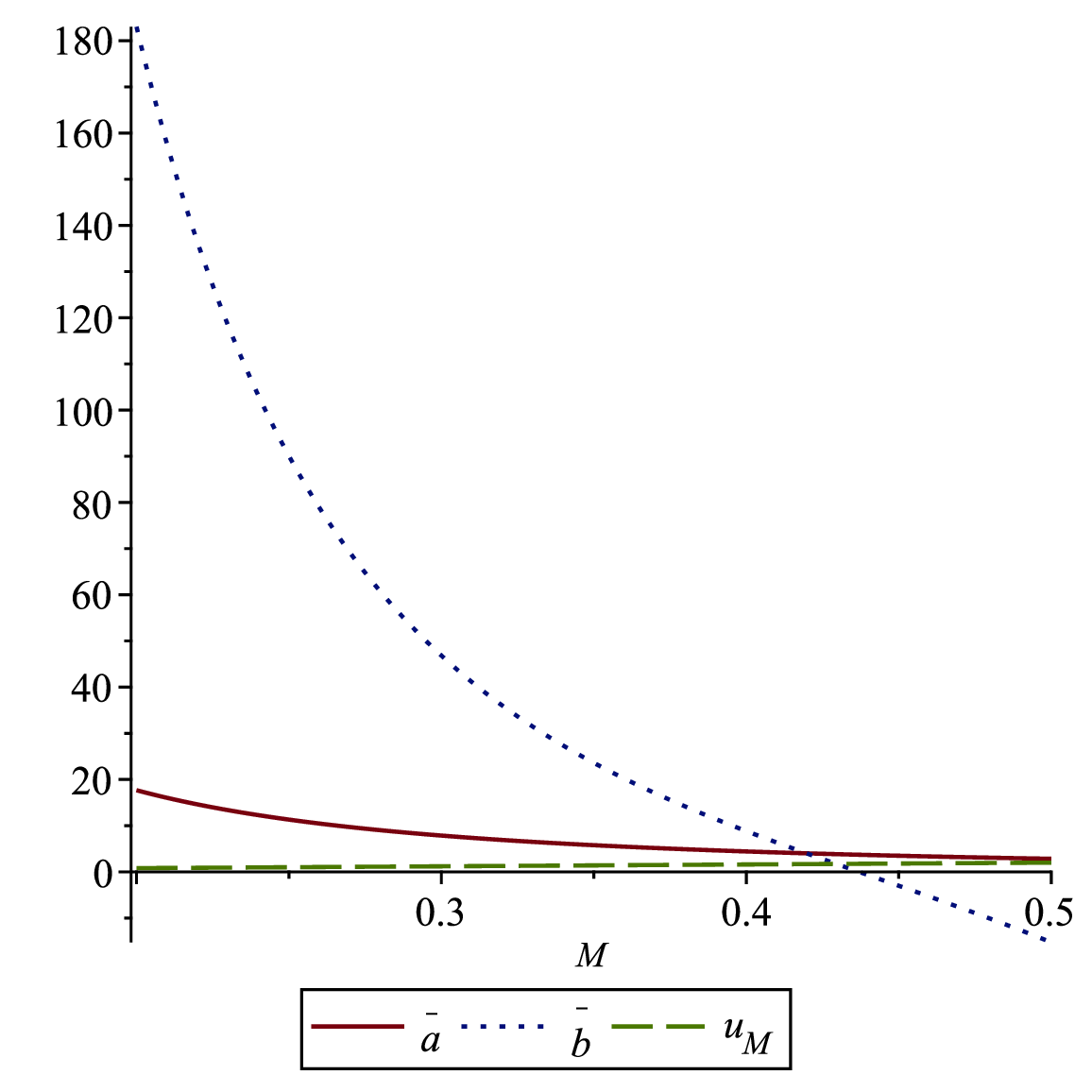}
\includegraphics[width=8.5cm]{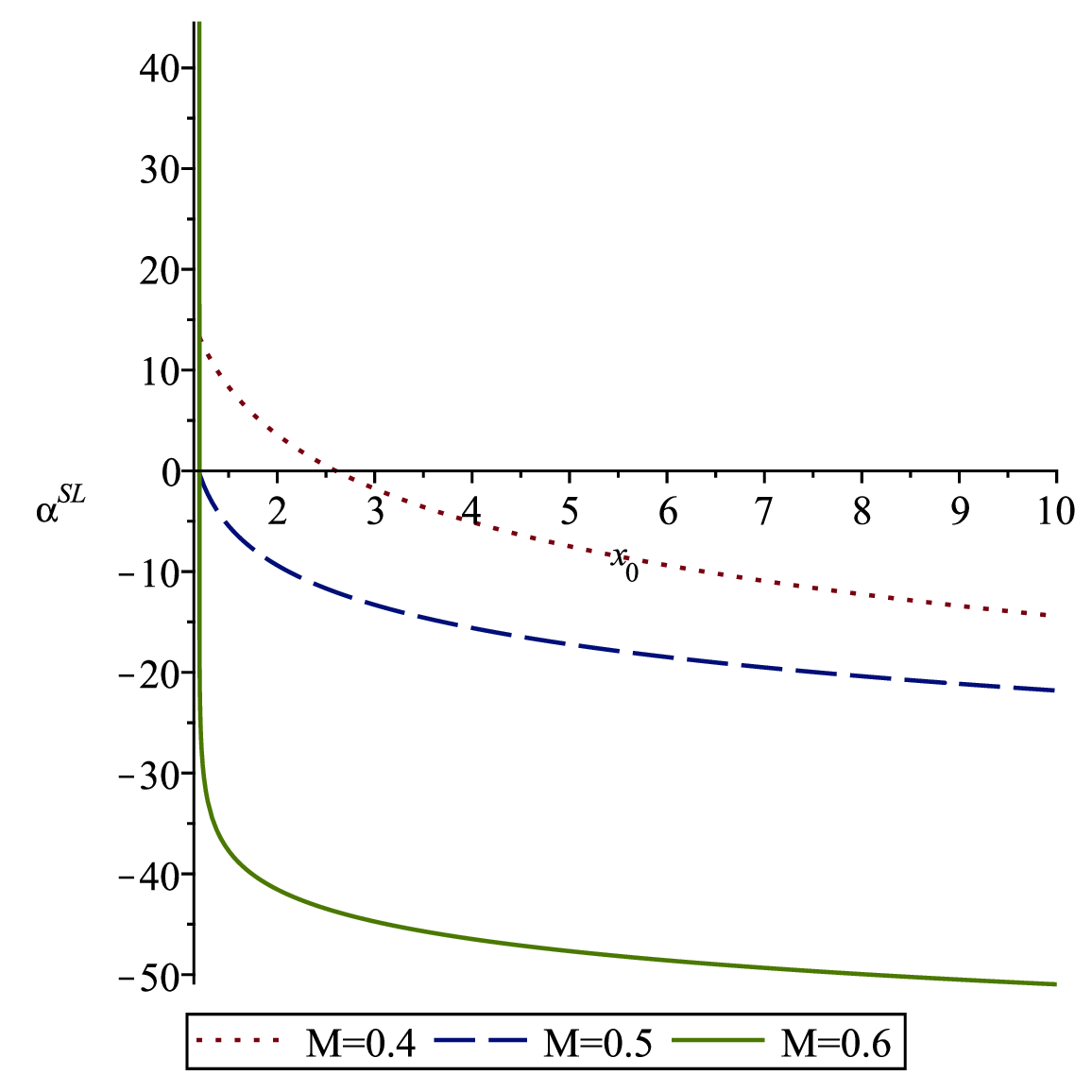}
\caption{ (Left) The above diagrams illustrate the dependence of the lensing coefficients 
$\bar{a}$, $\bar{b}$, and $\bar{u}_m$ on the parameter $M$. 
(Right) The deflection angle $\alpha(r_0)$ is plotted as a function of the closest 
approach distance $r_0$ for various values of $M$.
} \label{sl-r0}
\end{figure}

Assuming that the viewer and lens have angle separations of $D_{ol}$ and the image and lens have angle separations of $\phi=\frac{u}{D_{ol}}$, Eq.~\eqref{SL-da-r0} provides

\begin{equation}
     u=\sqrt{\frac{C(r_M)}{y(r_M)}}=\frac{r^2_{M}}{r_M-M},
\end{equation}

Expanding Eq.~\eqref{eq:ImpactParameter} yields

\begin{equation}
    u-u_M=\left(\frac{r^2_{M}}{r_M-M}\right)(r_0-r_M)^2.
\end{equation}

We express
\begin{equation}
    \bar{a}=\frac{a}{2}=\frac{\operatorname{csgn}(r_M) \left(\operatorname{csgn}(r_M) + 2\right) \sqrt{2} \operatorname{csgn}(r_M^2)}
{2(2 \operatorname{csgn}(r_M) + 1) r_M^2},\label{a-bar}
\end{equation}

\begin{equation}
    \bar{b}=\bar{a}\log\left(\frac{2\beta_{M}}{y_M}\right)+b_R-\pi,\label{b-bar}
\end{equation}

where,
\begin{equation}
    \beta_{m}=
\frac{\left(\frac{r_M^2}{2} - M^2\right) r_M^2 (M - 2r_M)^2}{8 (3M - 2r_M)^2},
\end{equation}
and
\begin{equation}
    y_M=y(r_{M}).
\end{equation}

Next, the deflection angle is expressed in terms of $\phi$ as

\begin{equation}
    \alpha(\phi)=-\bar{a}\log \left(\frac{\phi D_{ol}}{u_M}-1\right)+\bar{b}.
\end{equation}

\begin{figure}[h]
\includegraphics[width=8.5cm]{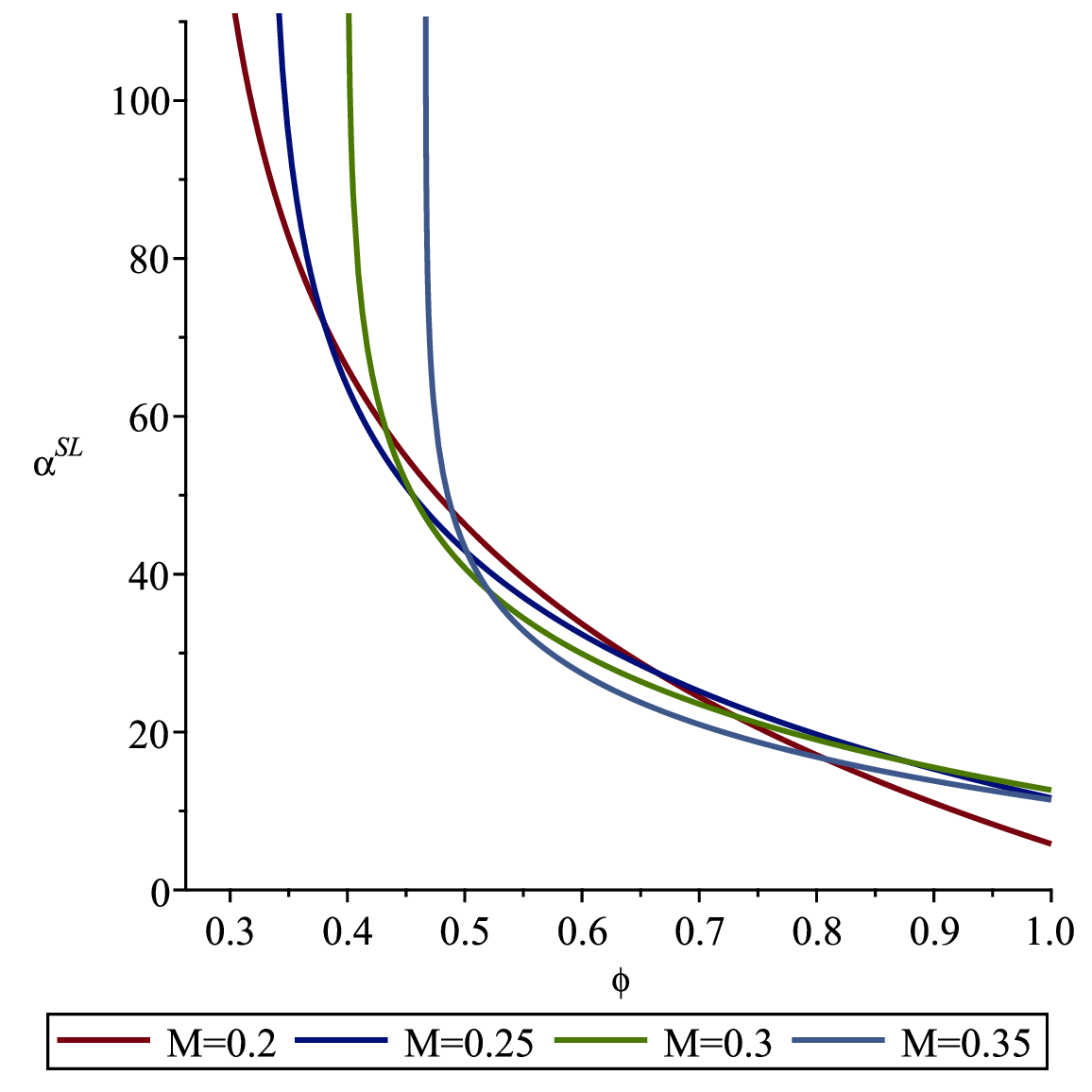}
\includegraphics[width=8.5cm]{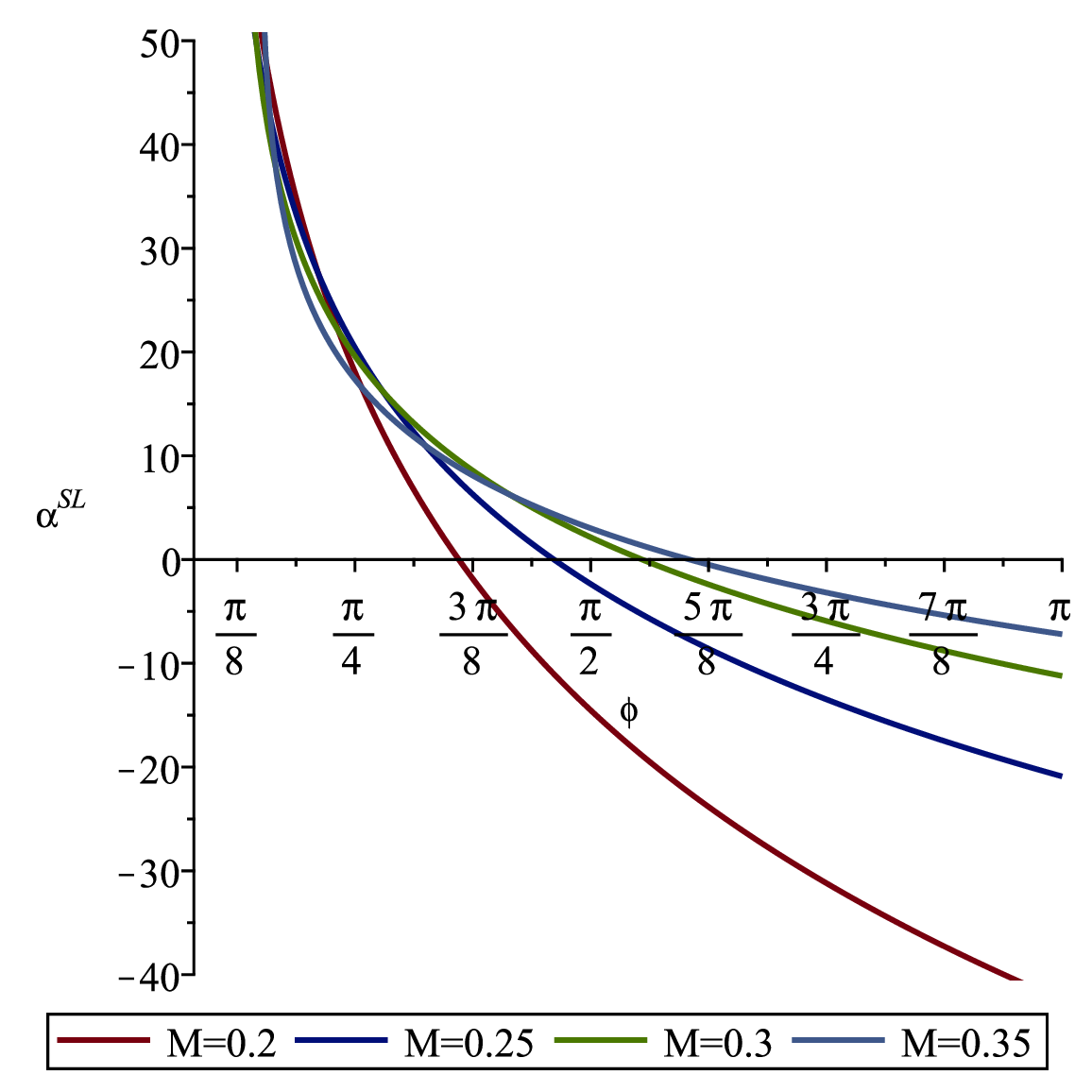}
\caption{In the above diagrams, the deflection angle $\alpha(\theta)$ is plotted   with respect to $\phi$ for the different values of $M$.} \label{sl-phi}
\end{figure}


\section{Image Analysis}

We present a concise summary of the image characteristics associated with the deflection angle obtained using both
formalisms, allowing for a direct comparison between the images produced by the Rindler--Ishak and Gauss--Bonnet
approaches and an analysis of the deflection angle in terms of observable quantities. In addition, we investigate the
image properties of the deflection angle for massless particles in the strong lensing. The angular diameter
distance between the observer and the source is denoted by $D_{os}$ that between the lens and the source by $D_{ls}$
and that between the observer and the lens by $D_{ol}$. Choosing the line connecting the observer and the lens as the
reference axis, we define $\phi$ as the angular separation between this axis and the tangent to the null geodesic at the
observer. The angle $\beta$ represents the angular separation between the reference axis and the tangent to the null
geodesic at the true source position. The deflection angles are denoted by $\alpha_{\mathrm{RI}}$ and
$\alpha_{\mathrm{GB}}$ corresponding to the Rindler--Ishak and Gauss--Bonnet methods respectively, while
$\alpha_{\mathrm{SL}}$ represents the strong lensing deflection angle for massless particles. A deflection angle is
considered positive when the lens is attractive and produces images located farther from the reference axis than the
actual source position whereas it is taken to be negative when the lens is repulsive and generates images closer to
the reference axis than the true source location~\cite{virbhadra2002gravitational}.

The lens formula  can be expressed as \cite{virbhadra1998role}:

\begin{equation}
\sin{(\phi-\gamma)}=\frac{D_{ls}}{D_{os}}\sin{\alpha(\phi)}.
\end{equation}

Next, the following represents a reduced Einstein deflection angle:
\begin{equation}
\widehat{\alpha(\phi)}= \sin^{-1}\left(\frac{D_{ls}}{D_{os}}\sin{\alpha(\phi)}\right).
\end{equation}

The magnification of the image is shown as

\begin{equation}
\mu=\left(\frac{\sin\gamma}{\sin\phi}\frac{d\gamma}{d\phi}\right)^{-1}.
\end{equation}

The points of singularity of the next two formulas represent the positions of the  radial critical curves and the tangential respectively :

\begin{equation}
    \mu_r=\left(\frac{d\gamma}{d\phi}\right)^{-1} ~~and~~ \mu_t=\left(\frac{\sin\gamma}{\sin\phi}\right)^{-1}.
\end{equation}

\begin{figure}[hbt!]
\includegraphics[width=5 cm]{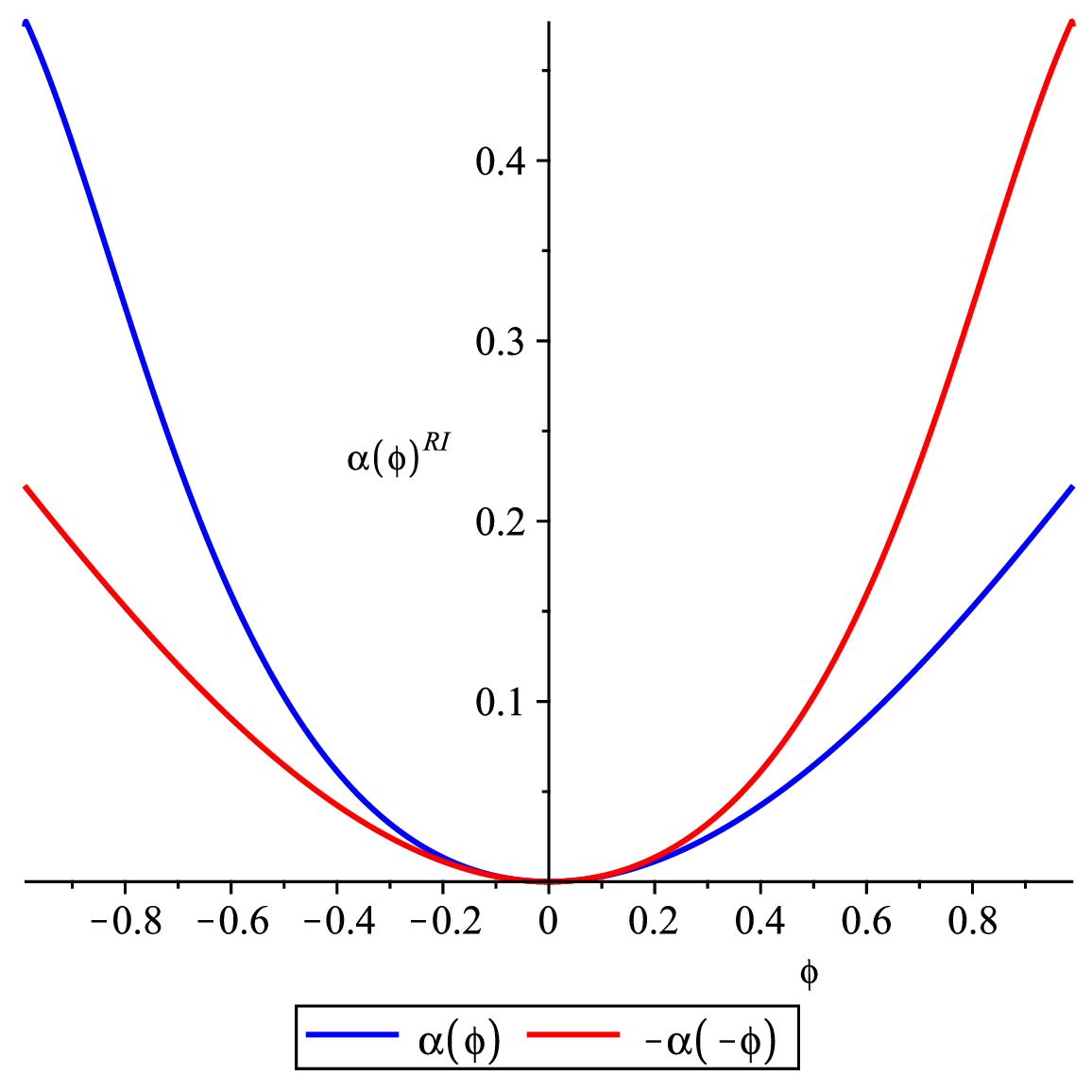}
\includegraphics[width=5 cm]{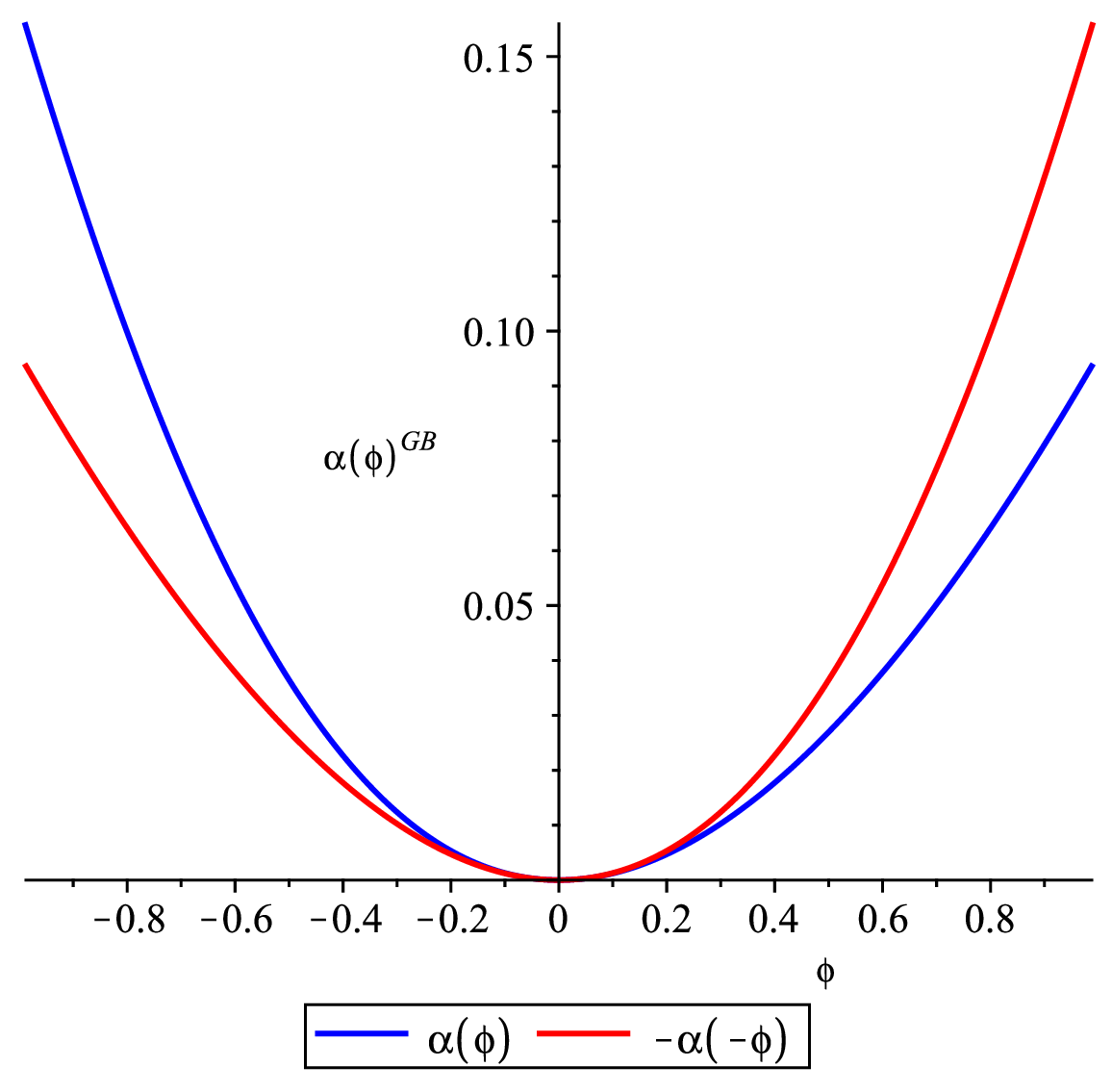}
\includegraphics[width=5 cm]{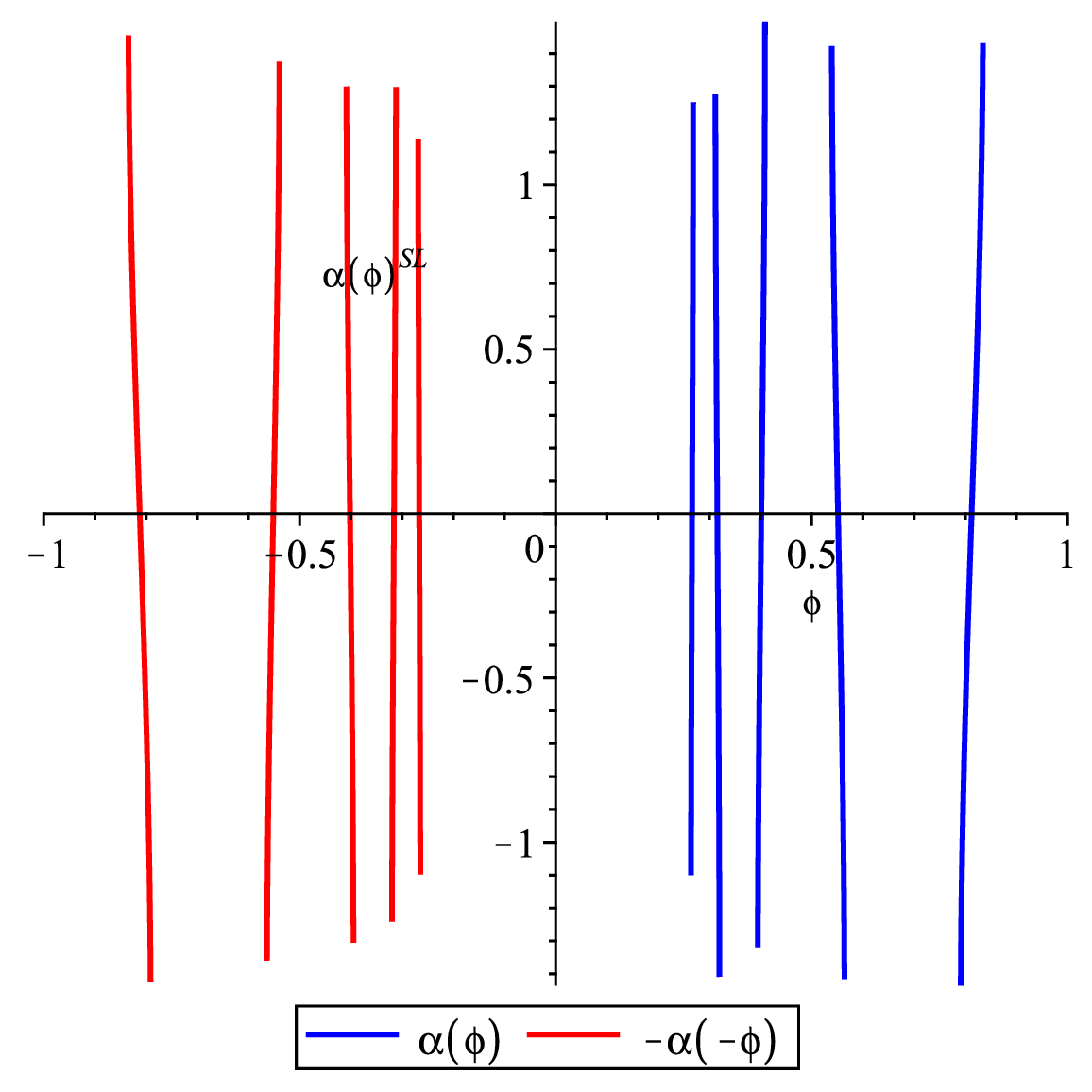}
\caption{(Left) For Rindler-Ishak method, the  deflection angle  $ \widehat{\alpha}(\phi)$ and $\widehat{-\alpha}(-\phi)$ are plotted
 with respect to $\phi$ for the parametric values $M=1, b=10, v=0.5$, $\frac{D_{ls}}{D_{os}}=\frac{1}{2}$ and $D_{ol}=1$. (Middle) For Gauss-Bonnet method, the deflection angle   $ \widehat{\alpha}(\phi)$ and $\widehat{-\alpha}(-\phi)$ are plotted
 with respect to $\phi$ for the parametric values $M=1, b=10, v=0.5$, $\frac{D_{ls}}{D_{os}}=\frac{1}{2}$ and $D_{ol}=1$. (Right) For Strong lensing method, the angle of deflection $ \widehat{\alpha}(\phi)$ and $\widehat{-\alpha}(-\phi)$ are plotted
 with respect to $\phi$ for the parametric values $M=0.5$, $\frac{D_{ls}}{D_{os}}=\frac{1}{2}$ and $D_{ol}=10$}\label{pnalpha1}
 \end{figure}

\begin{figure}[hbt!]
\includegraphics[width=5 cm]{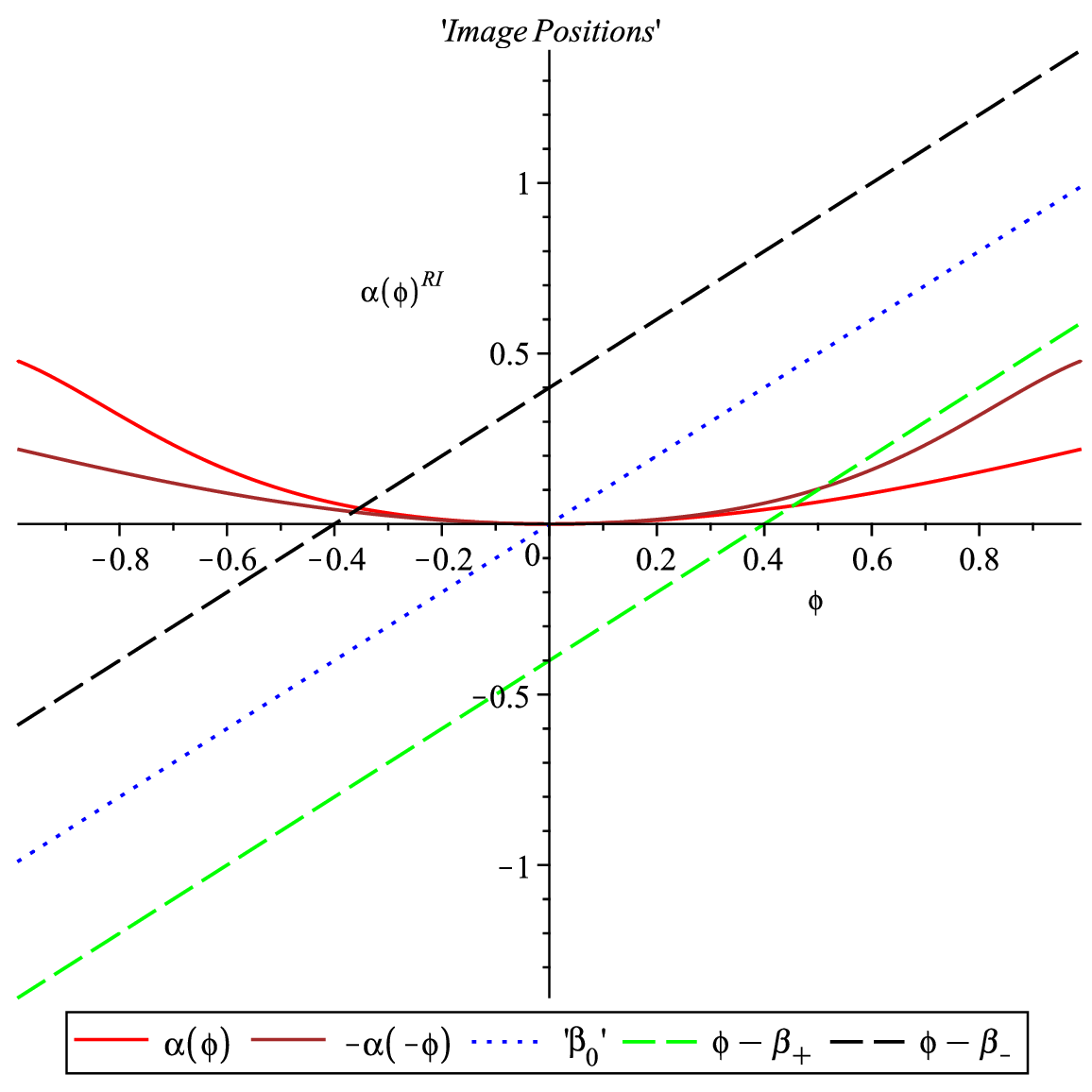}
\includegraphics[width=5 cm]{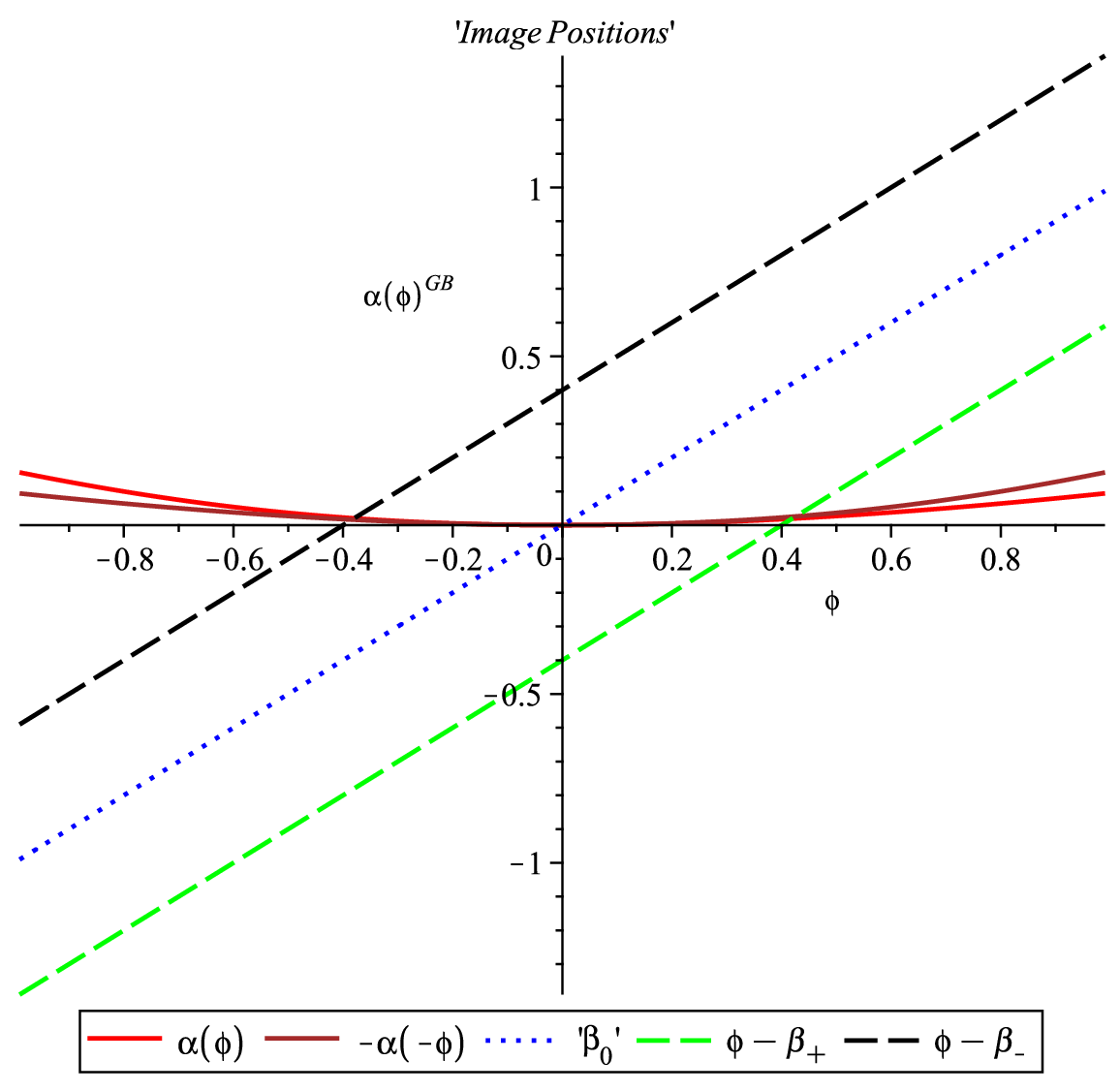}
\includegraphics[width=5 cm]{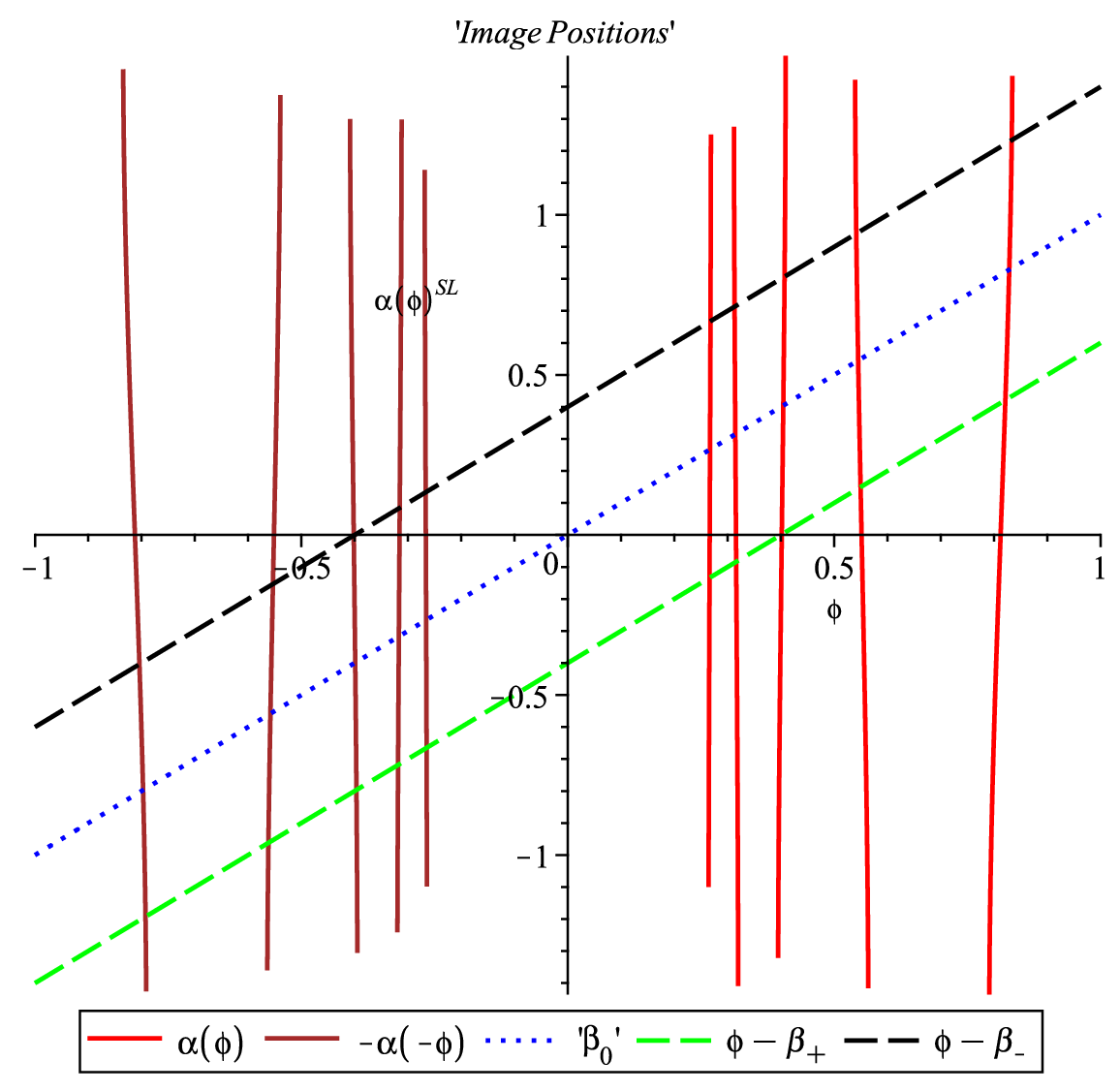}
\caption{ The dotted straight line passing through the origin represents the case $\gamma = 0$. 
In the Rindler--Ishak method, the Gauss--Bonnet method, and the strong-lensing regime, 
the deflection angles $\widehat{\alpha}(\phi)$ and $\widehat{-\alpha}(-\phi)$ are 
represented by the curves $\phi(\phi)-\gamma(\phi)$ and $-\phi(-\phi)-\gamma(-\phi)$, 
respectively. In the above figure, these quantities are plotted from left to right 
for a fixed value of $\gamma = 0.4$.
}\label{pnalpha2}
 \end{figure}
 

Using the Rindler--Ishak and Gauss--Bonnet formalisms, we plot the deflection angle $\widehat{\alpha}$ and the quantity $\phi-\beta$ as functions of $\phi$ in Figs.~\ref{pnalpha1} and \ref{pnalpha2}. Similarly, the functions $\widehat{-\alpha}$ and $-\phi-\beta$ are plotted as functions of $-\phi$ in the same figures. An alternative representation is also employed in which $\widehat{\alpha}$ and $\phi-\beta$ are plotted against $\phi$, while $\widehat{-\alpha}$ and $-\phi-\beta$ are plotted against $-\phi$, enabling the analysis of massless particles in the strong lensing. This approach allows us to examine the image configurations on both sides of the reference axis.

For both the Rindler--Ishak and Gauss--Bonnet methods, we fix the distance ratios as $\frac{D_{ls}}{D_{os}}=\frac{1}{2}, D_{ol}=1$. In the strong lensing case, we instead assume $\frac{D_{ls}}{D_{os}}=\frac{1}{2}, D_{ol}=10$ .
The source position $\beta=0$ is represented by a dotted straight line passing through the origin corresponding to perfect alignment of the observer, lens and source.

Within the Rindler--Ishak framework, the curves of $\widehat{\alpha}$ and $\widehat{-\alpha}$ as functions of $\phi$ are not intersected by the dotted straight line corresponding to $\beta=0$. The intersection of $\widehat{\alpha}$ and $\widehat{-\alpha}$ as functions of $\phi$ in Fig.~\ref{pnalpha2} (left) identifies the location of the tangential critical curve (TCC) which corresponds to the radius of the Einstein ring. The Gauss--Bonnet method yields an identical qualitative behavior: the dotted line corresponding to $\beta=0$ does not intersect the deflection angle curves in Fig.~\ref{pnalpha2} (middle) in agreement with the Rindler--Ishak results.

For a nonzero source position, specifically $\beta=0.4$ arcsec, we plot the functions $\phi-\beta$ and $-\phi-\beta$ and determine their intersections with the curves $\widehat{\alpha(\phi)}$ and $\widehat{-\alpha(-\phi)}$ respectively. In both approaches, no image formation is observed and remarkably the two methods yield identical results.

In the strong lensing, however, the dotted straight line corresponding to $\beta=0$ intersects the deflection angle curve at ten distinct points. The intersection of $\widehat{\alpha(\phi)}$ and $\widehat{-\alpha(-\phi)}$ as functions of $\phi$ which signifies the tangential critical curve (TCC) or equivalently the radius of the Einstein ring is clearly visible in Fig.~\ref{pnalpha2} (right).

\begin{figure}[hbt!]
\includegraphics[width=5.5 cm]{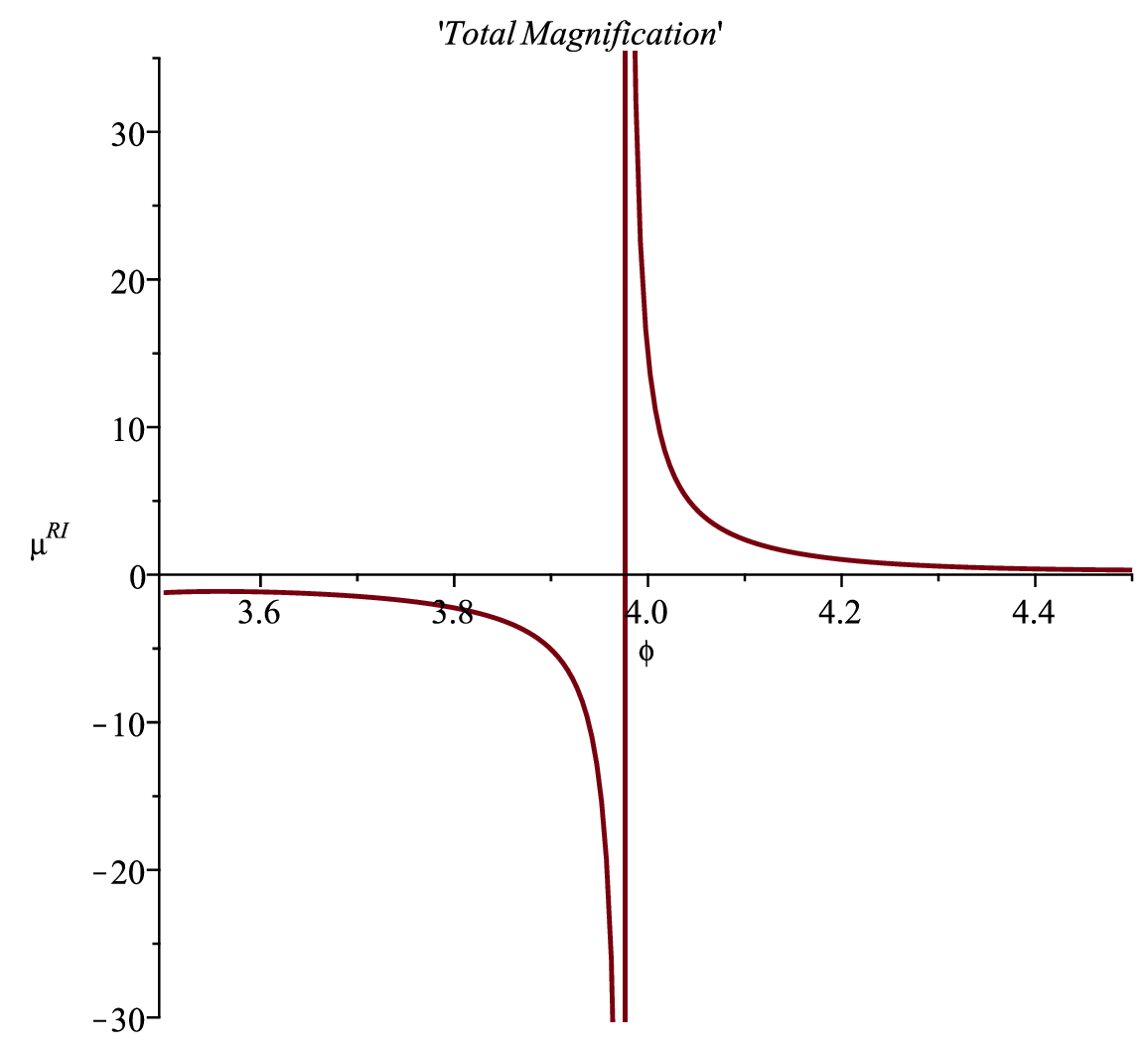}
\includegraphics[width=5.5 cm]{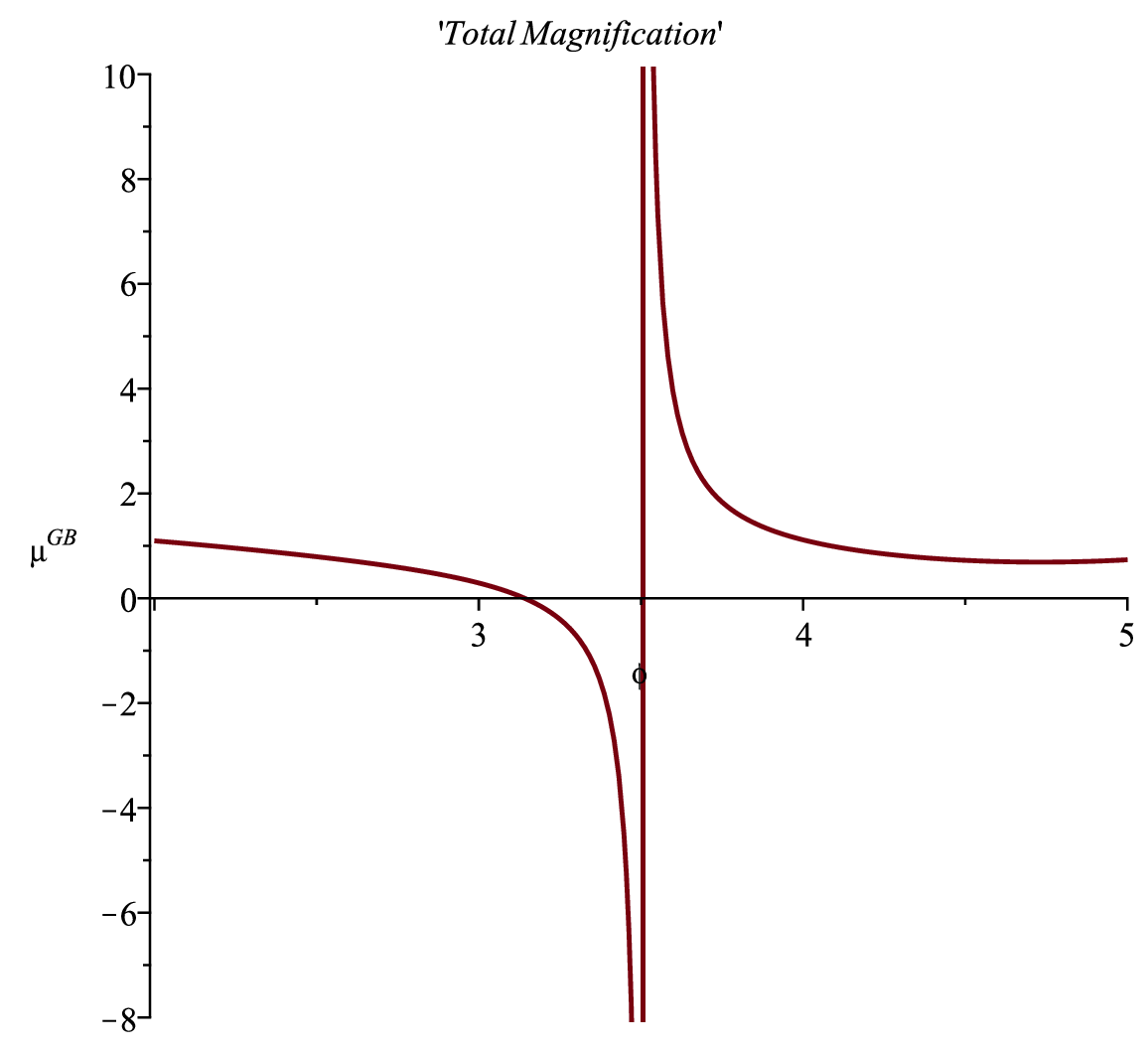}
\includegraphics[width=5.5 cm]{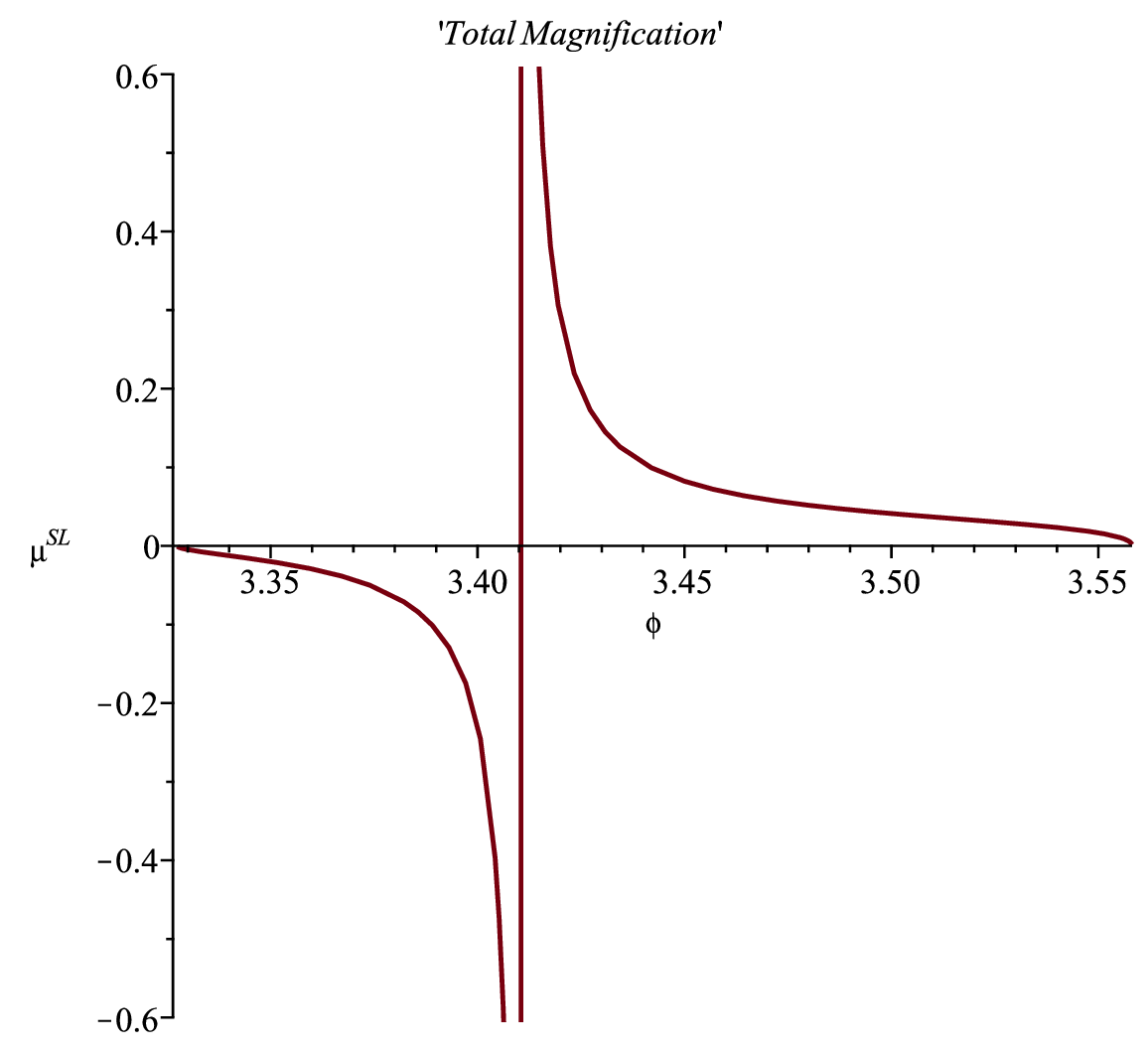}
\includegraphics[width=5.5 cm]{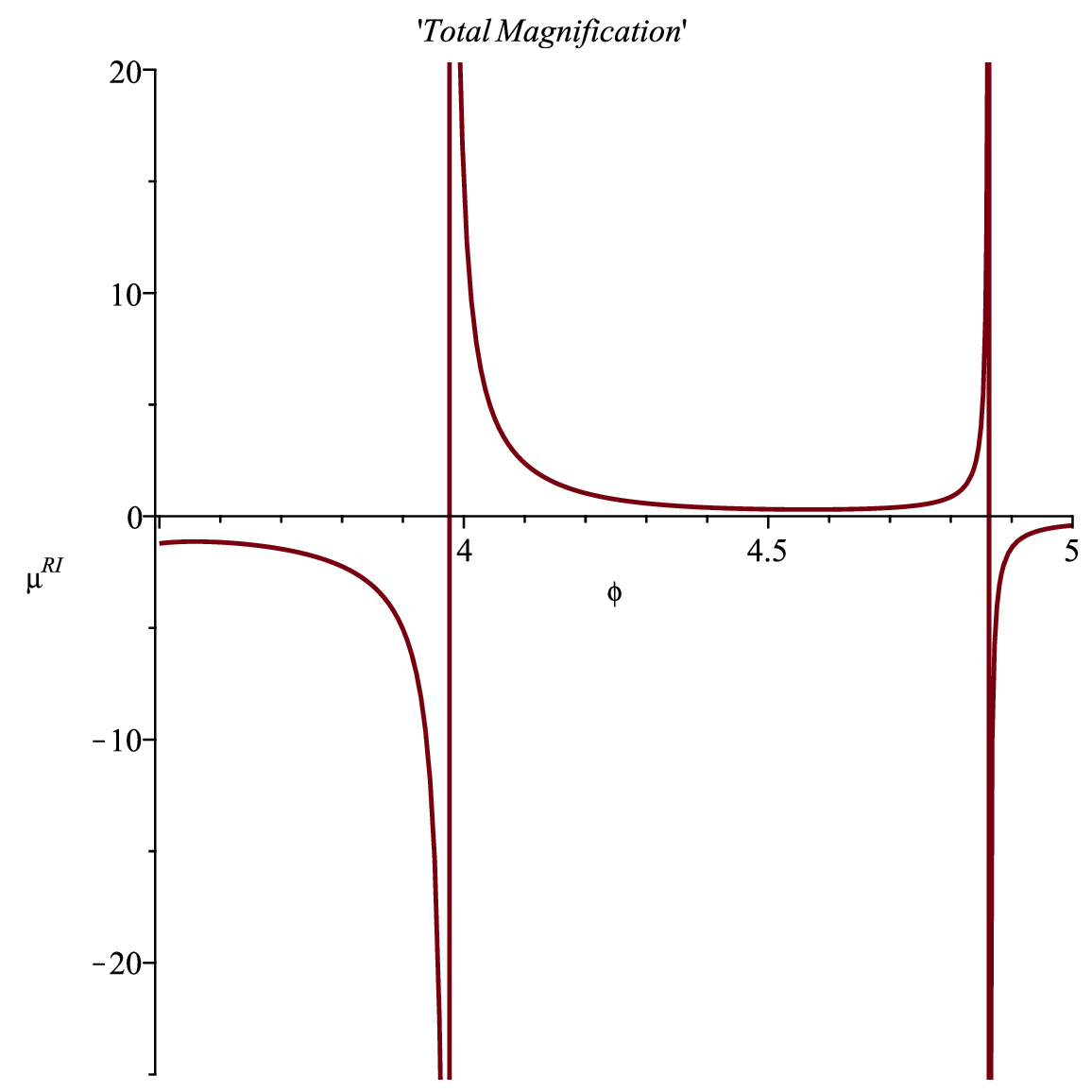}
\includegraphics[width=5.5 cm]{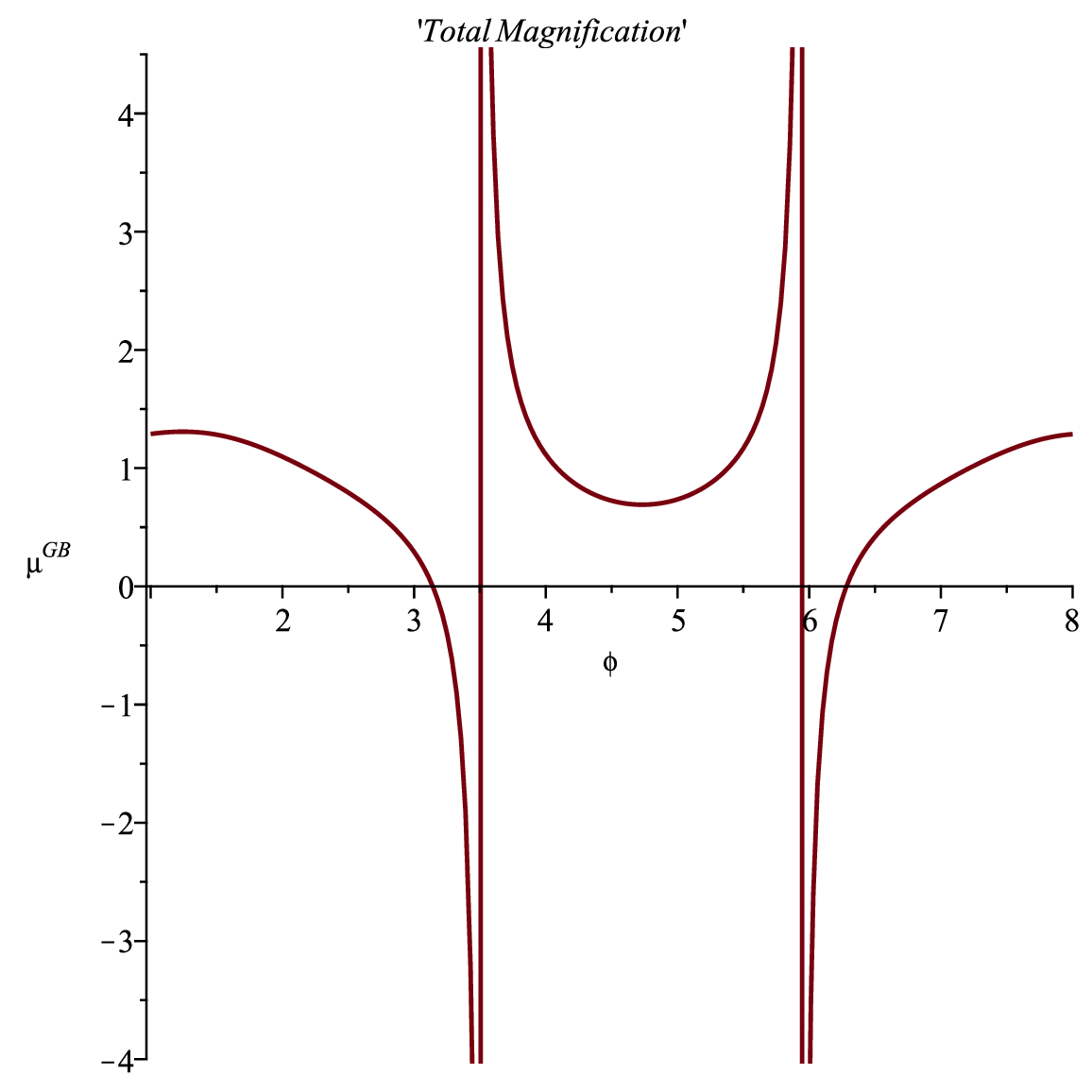}
\includegraphics[width=5.5 cm]{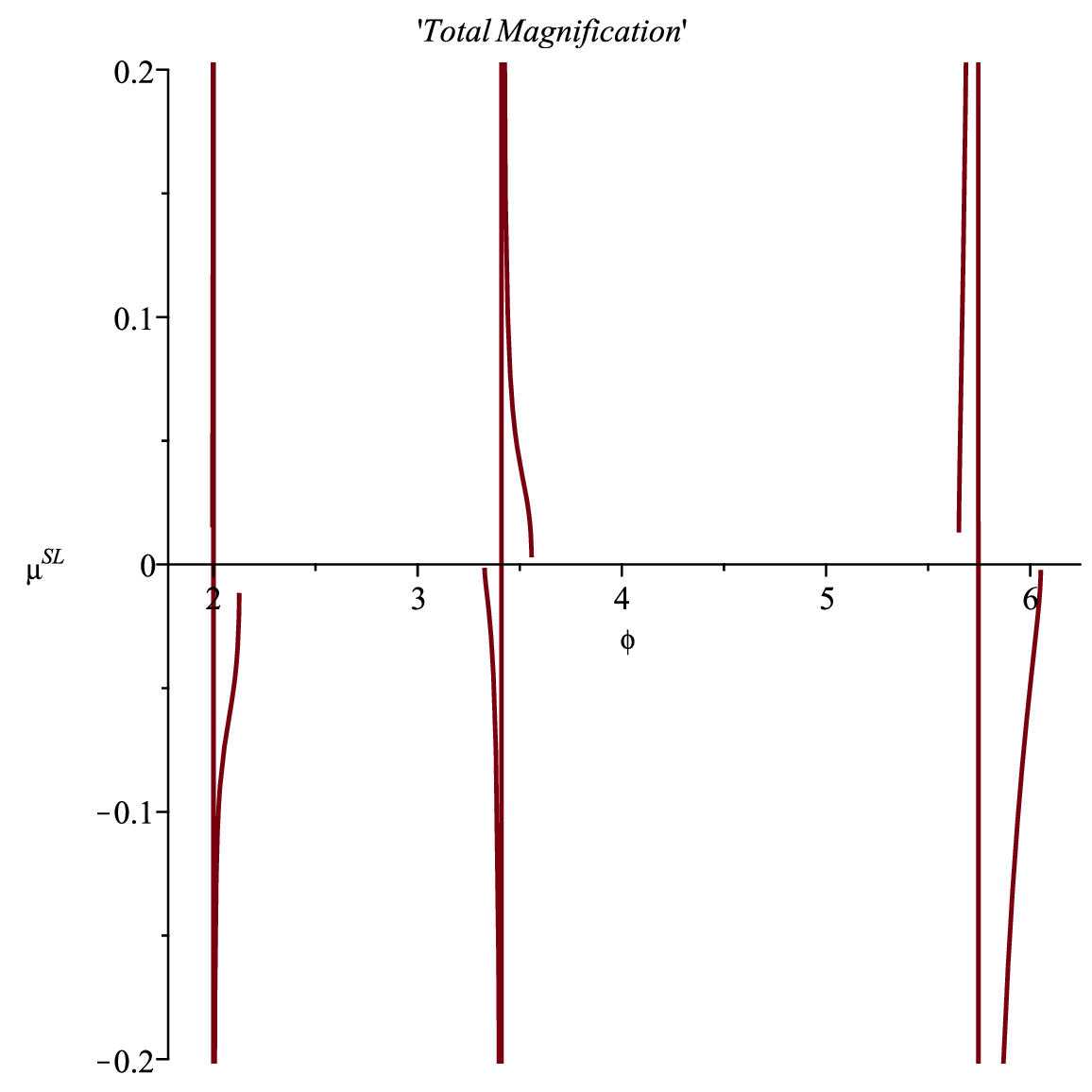}
\caption{(left) For the Rindler-Ishak method and (Middle) Gauss Bonnet methods, the total magnification $\mu^{RI}$ and $\mu^{GB}$ are plotted for the value of parameters $M=1, b=10, v=0.5$ and $\frac{D_{ls}}{D_{os}}=\frac{1}{2}$ taking $\gamma=0.4 $. (Right) For strong lensing, the total magnification $\mu^{SL}$ are plotted for the value of parameters $M=0.5$ and $\frac{D_{ls}}{D_{os}}=\frac{1}{2}$ taking $\gamma=0.4 $.}\label{tmagni1}
\end{figure}

\begin{figure}[hbt!]
\includegraphics[width=5.5 cm]{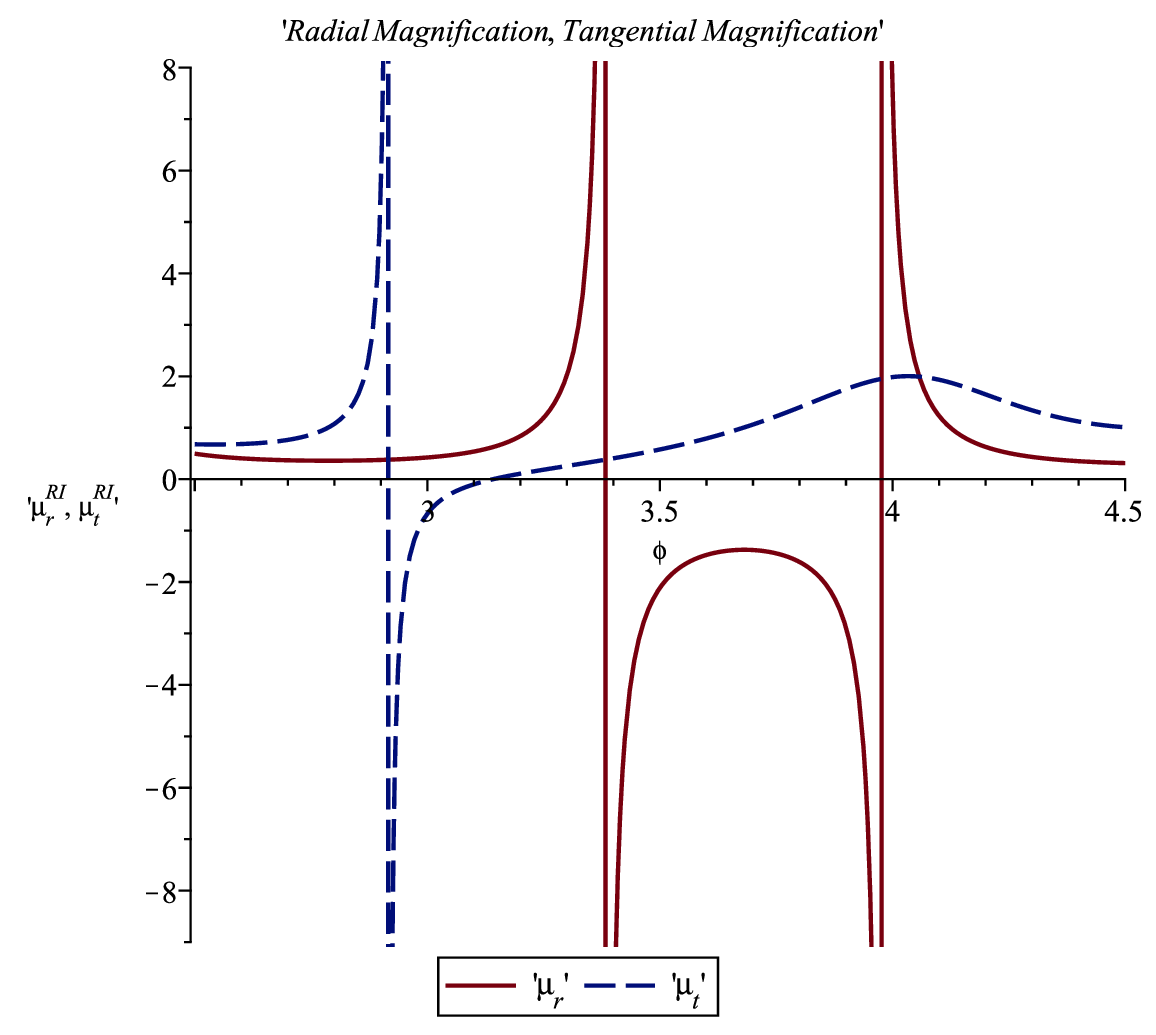}
\includegraphics[width=5.5 cm]{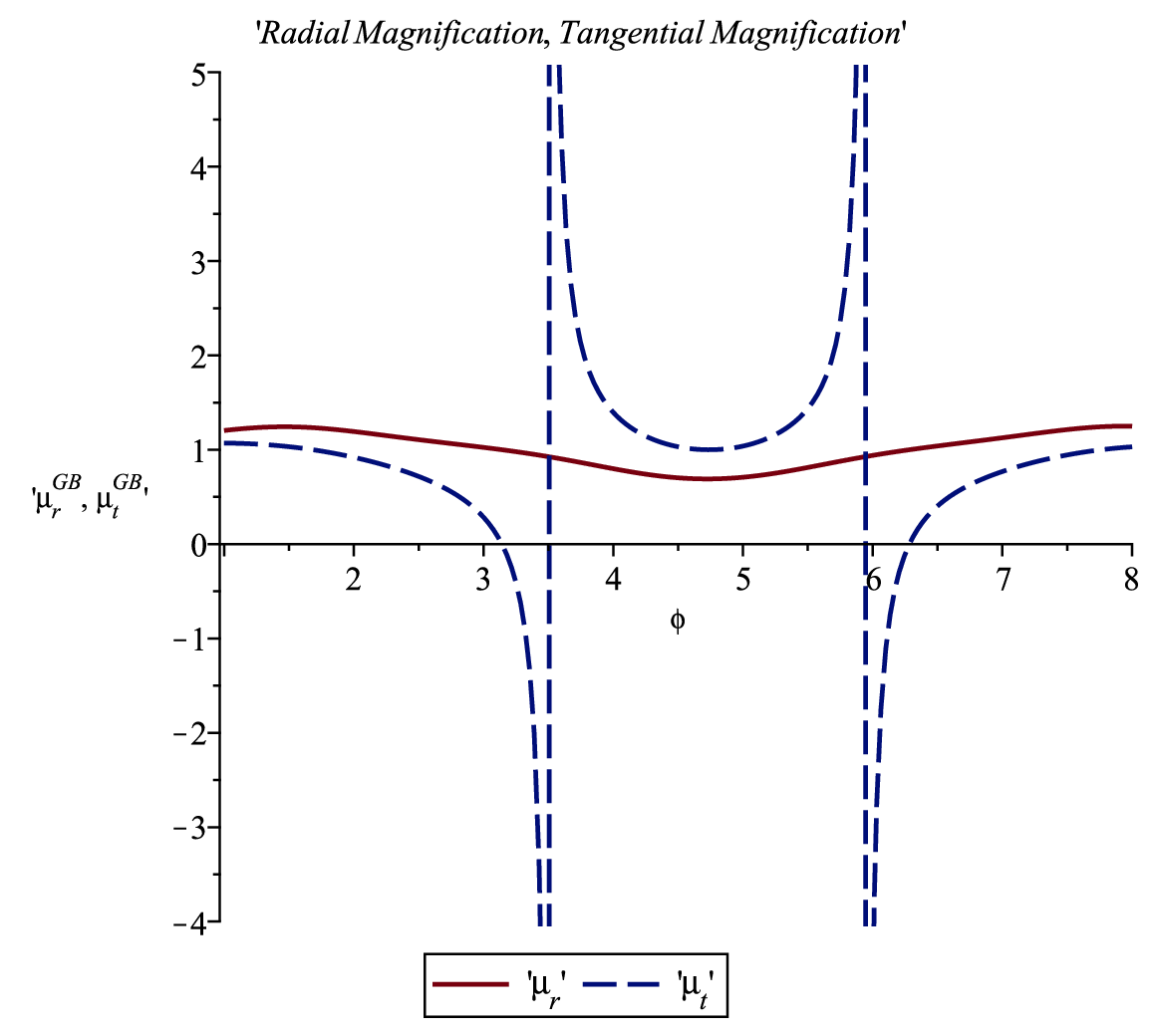}
\includegraphics[width=5.5 cm]{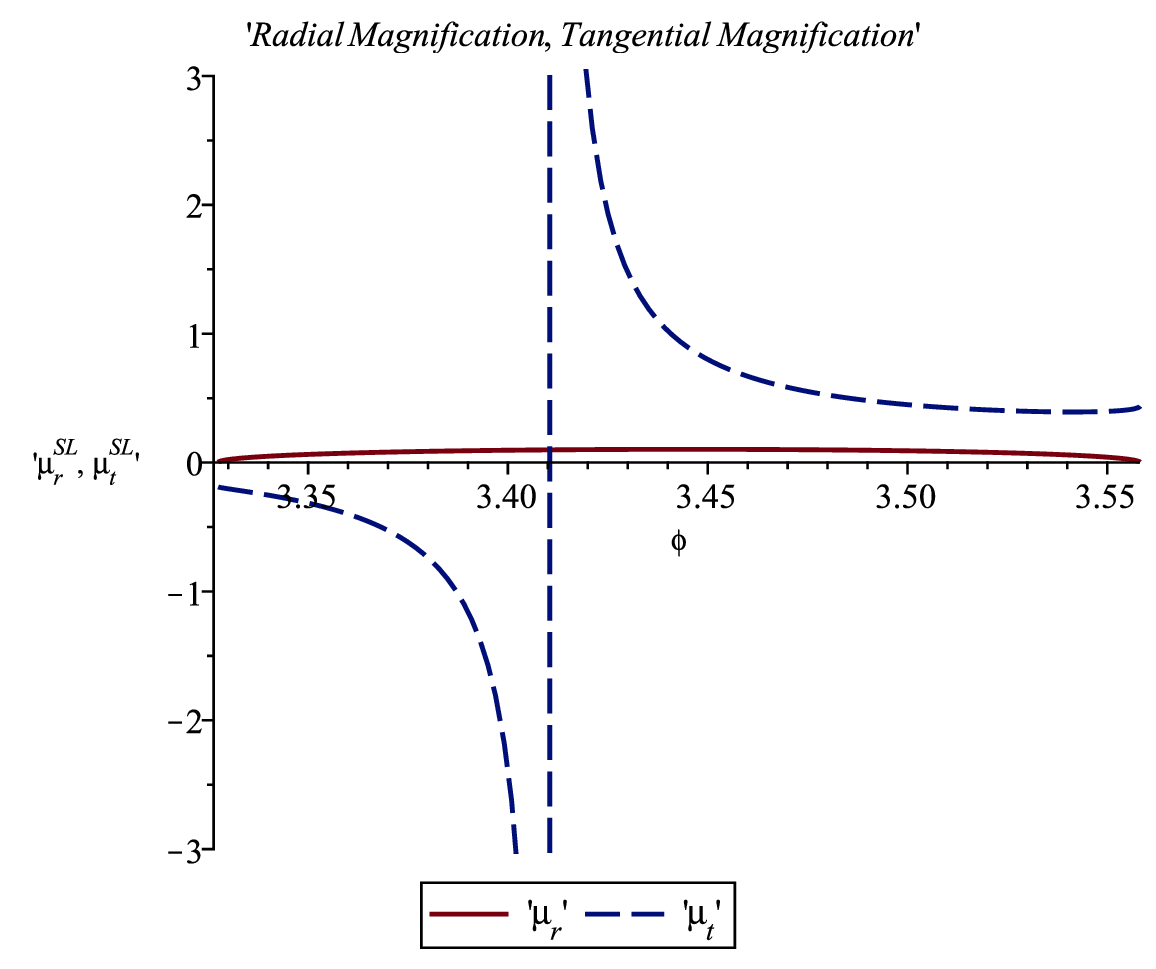}
\caption{ (left) For the Rindler-Ishak method  and (Middle) Gauss Bonnet methods, the tangential $\mu_t$ and radial magnifications $\mu_r$ are plotted with parametric values as  $M=1,b=10, v=0.5$ and $\frac{D_{ls}}{D_{os}}=\frac{1}{2}$, taking $\gamma=0.4 $.  (Right) For strong lensing, the tangential $\mu_t$ and radial magnifications $\mu_r$ are plotted for the value of parameters as $M=0.5$ and $\frac{D_{ls}}{D_{os}}=\frac{1}{2}$, taking $\gamma=0.4 $.}\label{radialmagni}
\end{figure}

The total magnification $\mu^{RI}$ and $\mu^{GB}$ are plotted in Fig.~\ref{tmagni1} for the values of the parameters $M =1$, $b= 10, v=0.5$,$D_{ol}=10M$, $\frac{D_{ls}}{D_{os}}=\frac{1}{2}$ and $\beta=0.4 $ corresponding to Rindler-Ishak (left figues) and Gauss-Bonnet(middle figures ) respectively and for strong lensing, the total magnification $\mu^{SL}$  is plotted in Fig.~\ref{tmagni1} (right) for the values of the parameters $M =0.5$, $D_{ol}=10M$, $\frac{D_{ls}}{D_{os}}=\frac{1}{2}$ and $\beta=0.4 $.
In the same way, the tangential $\mu_{t}$ and radial magnifications $\mu_{r}$ are plotted in the Fig.~\ref{radialmagni} with the parametric values $M =1$, $b= 10, v=0.5$,$D_{ol}=10M$, $\frac{D_{ls}}{D_{os}}=\frac{1}{2}$ and $\beta=0.4 $ for the Rindler-Ishak(left) and Gauss-Bonnet(middle) repectively. Also for strong lensing,  the tangential $\mu_{t}$ and radial magnifications $\mu_{r}$ are plotted in the Fig.~\ref{radialmagni} (right) for the values of the parameters $M =0.5$, $D_{ol}=10M$, $\frac{D_{ls}}{D_{os}}=\frac{1}{2}$ and $\beta=0.4 $. The locations of the radial critical curves (RCC) and tangential critical curves (TCC) are indicated by the points of singularities of radial magnifications $\mu_{r}$ and tangential magnifications $\mu_{t}$ respectively. In every instance, the magnification drops off sharply while $\phi$ is increased more.

\begin{figure}[hbt!]
\includegraphics[scale=0.3]{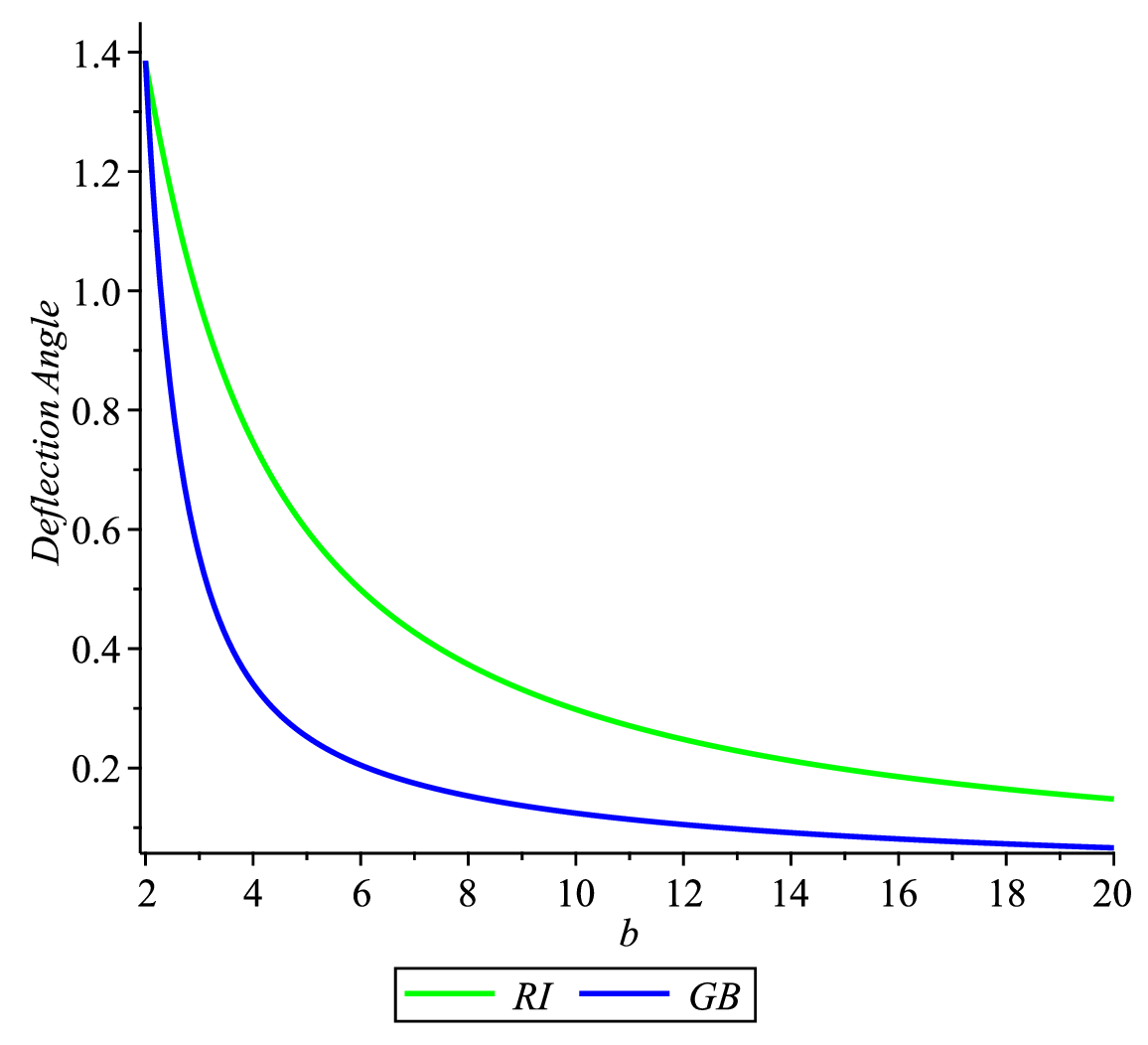}
\includegraphics[scale=0.3]{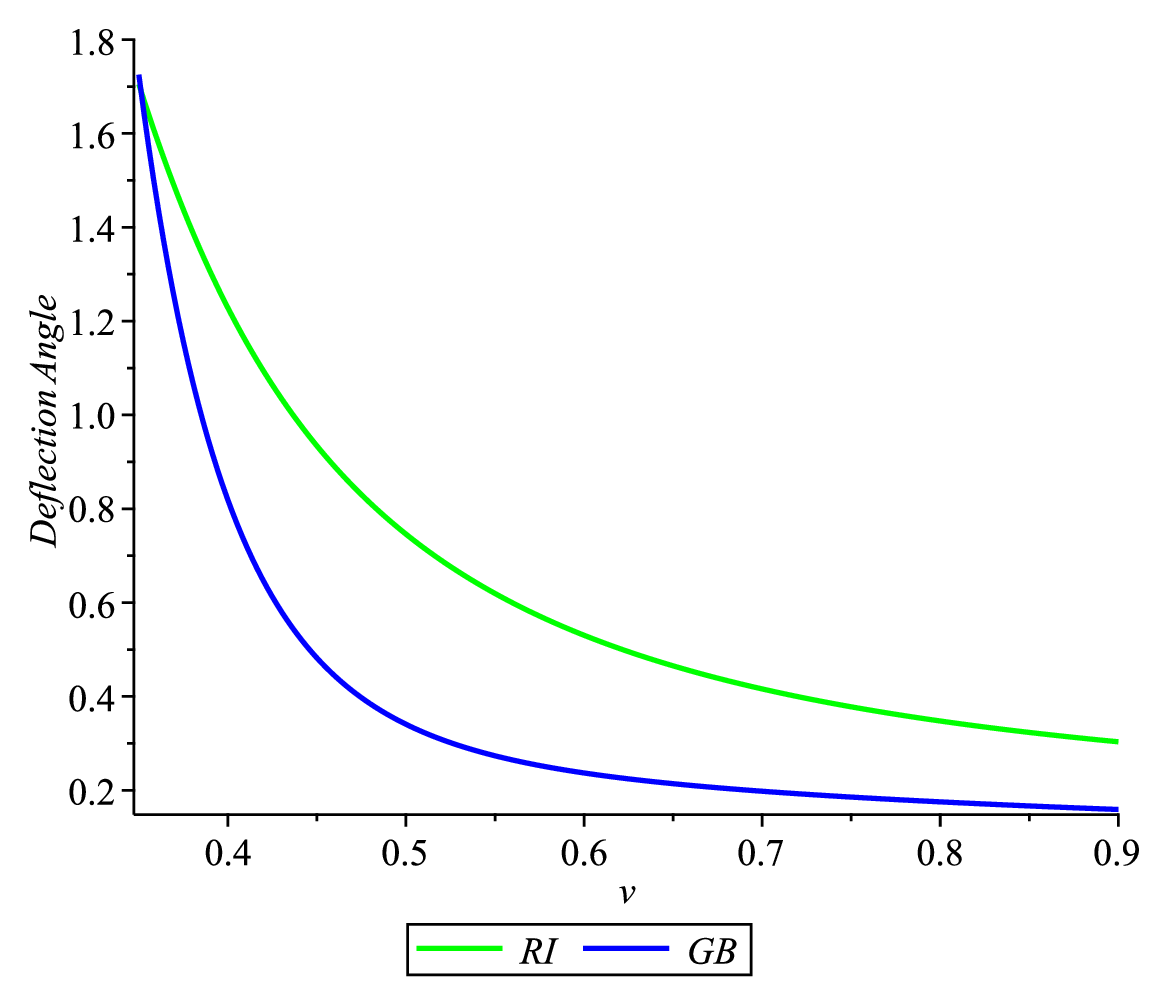}
\includegraphics[scale=0.3]{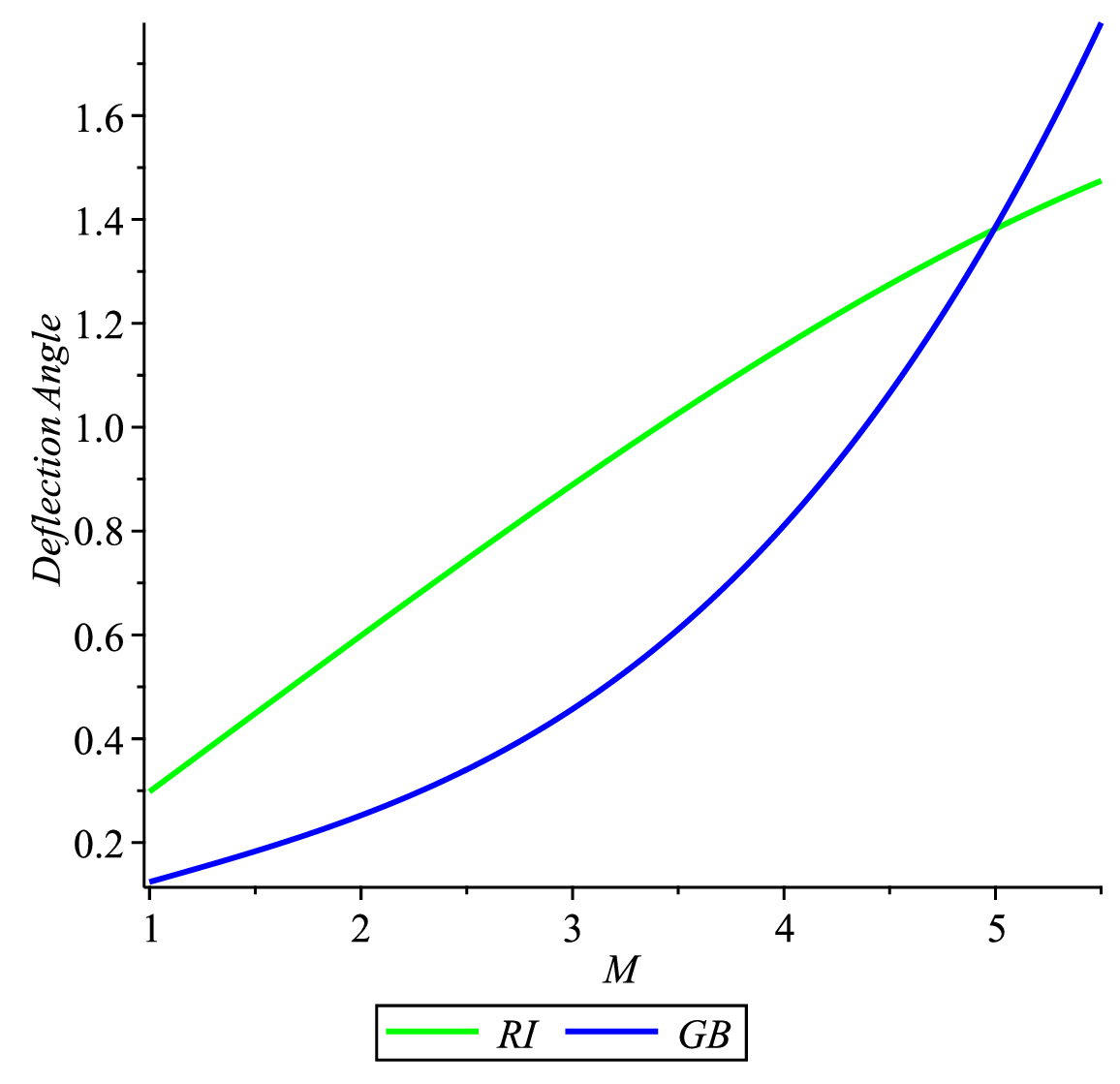}
\caption{A graphical comparison between $\alpha^{RI}$ and $\alpha^{GB(1)}$ plotted with respect to the  impact parameter $b$ (Left), velocity $v$ (Middle) and the mass of the black hole $M$ (Right) for the value of  $\phi=\frac{\pi}{4}$ .}  \label{comparison1}
\end{figure}

\begin{figure}[hbt!]
\includegraphics[scale=0.3]{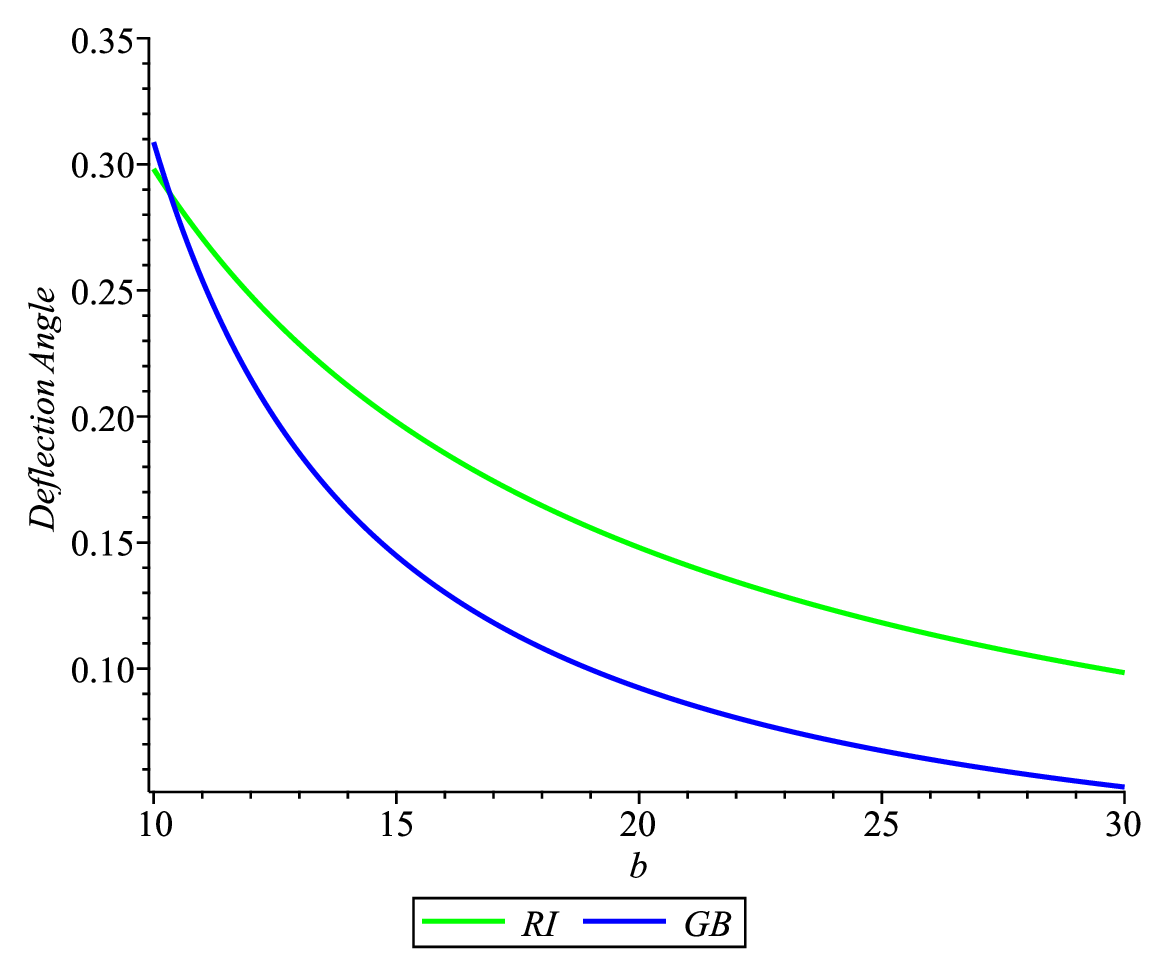}
\includegraphics[scale=0.3]{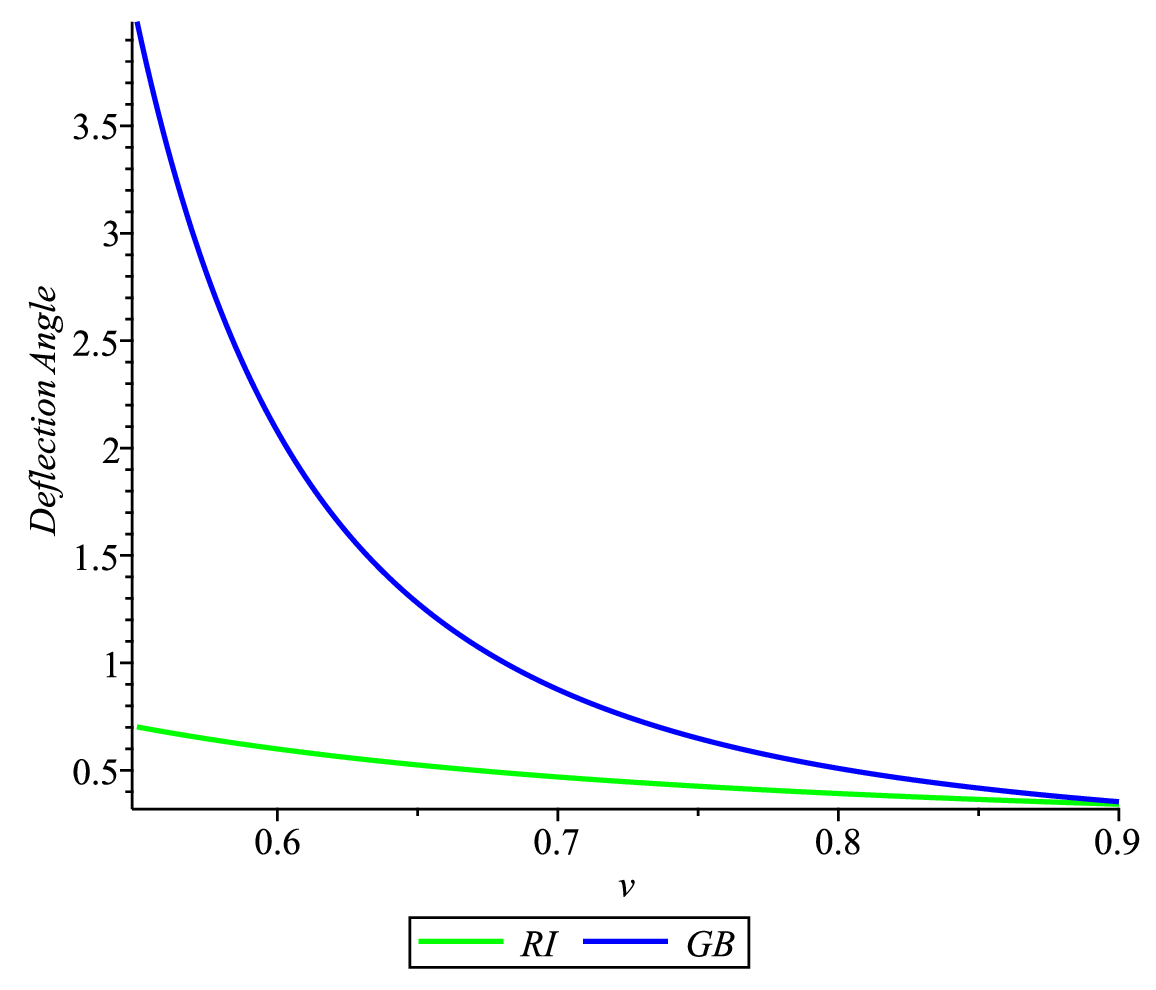}
\includegraphics[scale=0.3]{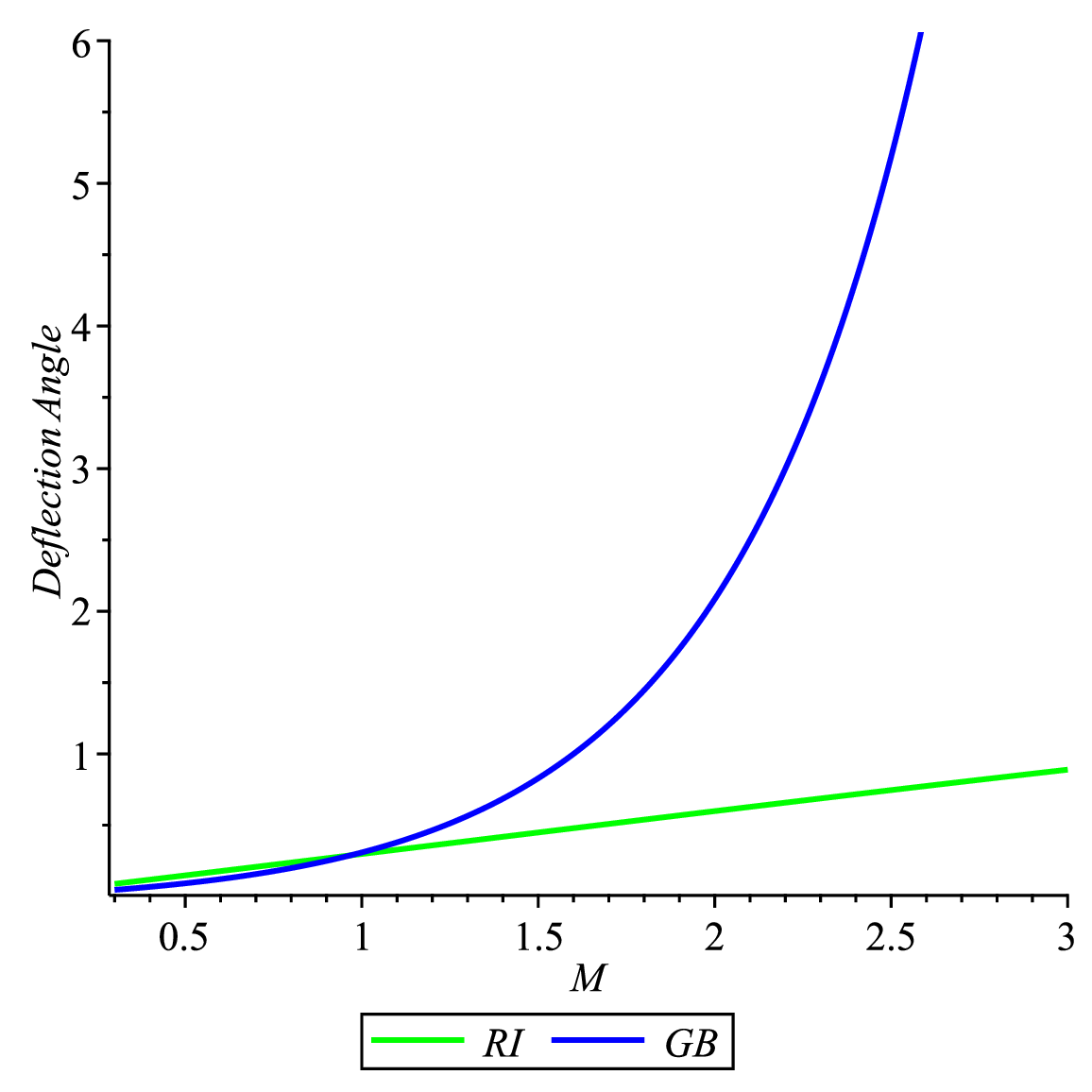}
\caption{A graphical comparison between $\alpha^{RI}$ and $\alpha^{GB(2)}$ plotted with respect to the impact parameter $b$ (Left), with respect to velocity $v$ (Middle) and with respect to mass of the black hole $M$ (Right) for the value of  $\phi=\frac{\pi}{4}$.}  \label{comparison2}
\end{figure}

\section{Shadow cast} \label{sec6}
Here, we investigate the shadow produced by the black hole under consideration. To this end, we first describe the photon sphere associated with the black hole. The null geodesics of the BBMB black hole \eqref{bbmb_metric} can be analyzed using the Hamilton-Jacobi formalism, where the motion of particles in the black hole spacetime is governed by the Hamilton-Jacobi equation, presented below
\begin{eqnarray}
    \frac{\partial \mathcal{J}}{\partial \sigma} =-\frac{1}{2}g^{\alpha\beta}\frac{\partial \mathcal{J}}{\partial x^\alpha} \frac{\partial \mathcal{J}}{\partial x^\beta}.
\end{eqnarray}
 where $\mathcal{J}$ represents the Jacobi action. Furthermore, the Lagrangian for a test particle moving in the equatorial plane of the black hole \eqref{bbmb_metric} is given by 
 \begin{eqnarray}
     \mathcal{L} = \frac{1}{2} \left(g_{tt}\dot{t}^2+g_{rr}\dot{r}^2+g_{\phi\phi}\dot{\phi}^2\right).\label{L}
 \end{eqnarray}

The Jacobi action for the photon can now be written in a separable form as
\begin{eqnarray}
    \mathcal{J} = -Et+l\phi+\mathcal{J}_r(r)+\mathcal{J}_\theta(\theta),
\end{eqnarray}
where $\mathcal{J}_r(r)$ and $\mathcal{J}_\theta(\theta)$ denote functions of the radial coordinate $r$ and the angular coordinate $\theta$ respectively. Here, $E$ and $l$ are the energy and angular momentum, which for the black hole \eqref{bbmb_metric} are given by
\begin{eqnarray}
    E &=&\frac{d\mathcal{L}}{dt} =  -f(r)\dot{t},~~~~~~~ l= \frac{d\mathcal{L}}{d\phi} = r^2 \sin^2\theta \dot{\phi}.
\end{eqnarray}

 Thus, the geodesic equations can be written as
\begin{eqnarray}
    \frac{dt}{d\sigma} &=& \frac{E}{f(r)}, ~~
    \frac{d\phi}{d\sigma} = -\frac{l}{r^2 \sin^2\theta},~~
    \frac{dr}{d\sigma}=\pm \frac{\sqrt{\mathcal{R}(r)}}{r^2},~~
    \frac{d\theta}{d\sigma}=\pm \frac{\sqrt{\Theta(\theta)}}{r^2},\label{em}
\end{eqnarray}
where
\begin{eqnarray}
    \mathcal{R}(r) = r^4E^2-(\mathcal{C}+l^2)r^2 f(r),~~~\Theta(\theta) = \mathcal{C}-l^2 \cot\theta,
\end{eqnarray}
with $\mathcal{C}$ being a constant known as the Carter separation constant. 

We now introduce two dimensionless impact parameters, $\eta$ and $\xi$ which depend on $\mathcal{C}$, $E$ and $l$  are defined as
\begin{eqnarray}
    \eta = \frac{\mathcal{C}}{E^2},~~~~\xi = \frac{l}{E}.
\end{eqnarray} 

Consequently, the above dimensionless impact parameters yield the following form for $\mathcal{R}(r)$
\begin{eqnarray}
    \mathcal{R}(r) = r^4E^2-r^2 E^2(\xi^2+\eta)f(r).\label{R}
\end{eqnarray}

Here, we concentrate on spherical photon orbits of constant radius $r$ characterized by $\dot{r}=0$ and $\ddot{r}=0$. The corresponding fixed radius $r=r_{ph}$ is referred to as the photon sphere radius. For a distant observer, photons approaching the black hole \eqref{bbmb_metric} near its equatorial plane follow unstable circular orbits:
\begin{eqnarray}
\mathcal{R}(r)|_{r=r_{ph}} = 0,~\text{and}~ \mathcal{R}'(r)|_{r=r_{ph}} = 0.\label{RC}
\end{eqnarray}

Now, the first condition of Eq. (\ref{RC}) leads to the following result
\begin{eqnarray}
\xi^2+\eta = \frac{r_{ph}^2}{f(r_{ph})}.\label{xieta}
\end{eqnarray}

 Moreover, the simultaneous satisfaction of both conditions in Eq. (\ref{RC}) leads to the following result for the present BBMB black hole
\begin{eqnarray}
  r_{ph}^2-3M r_{ph}+2M^2= 0.\label{ps}
\end{eqnarray}
It is clear from Eq.~(\ref{ps}) that there are two positive real roots, $r_{ph} = M$ and $r_{ph} = 2M$. Here, $r = M$ corresponds to the event horizon of the BBMB black hole \eqref{bbmb_metric}, while the photon sphere is located outside the horizon. Consequently, the photon sphere radius for the present BBMB black hole is $r_{ph} = 2M$.

\begin{figure}[!htbp]
\begin{center}
\begin{tabular}{rl}
\includegraphics[width=5cm]{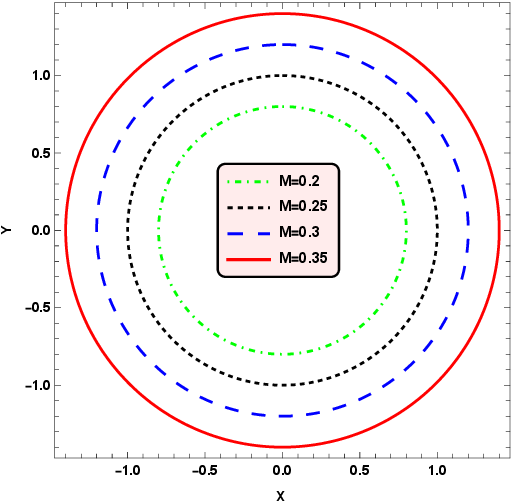}
\end{tabular}
\end{center}
\caption{ Shadow Profiles of the present black hole.}\label{fig14}
\end{figure}

We now proceed to estimate the shadow radius of the black hole under study. For this purpose, we introduce the celestial coordinates $X$ and $Y$ defined as follows \cite{vazqueznuovo}
\begin{eqnarray}
    X &=& \lim_{r_0\rightarrow \infty}\left(-r_0\sin\theta_0\left[\frac{d\phi}{dr}\right]_{r_0,\theta_0}\right),~~~~
    Y = \lim_{r_0\rightarrow \infty}\left(r_0\left[\frac{d\theta}{dr}\right]_{r_0,\theta_0}\right).\label{y}
\end{eqnarray}
Here, $(r_0, \theta_0)$ denotes the position coordinate of the observer. For the null geodesic, the celestial coordinates (\ref{y}) can be written as follows
\begin{eqnarray}
    X &=& -\frac{\xi}{\sin\theta},~~~~~ Y = \pm \sqrt{\eta -\xi^2 \cot^2\theta},\label{y1}
\end{eqnarray}

\begin{figure} [hbt!]
\centering
	\includegraphics[width=5cm]{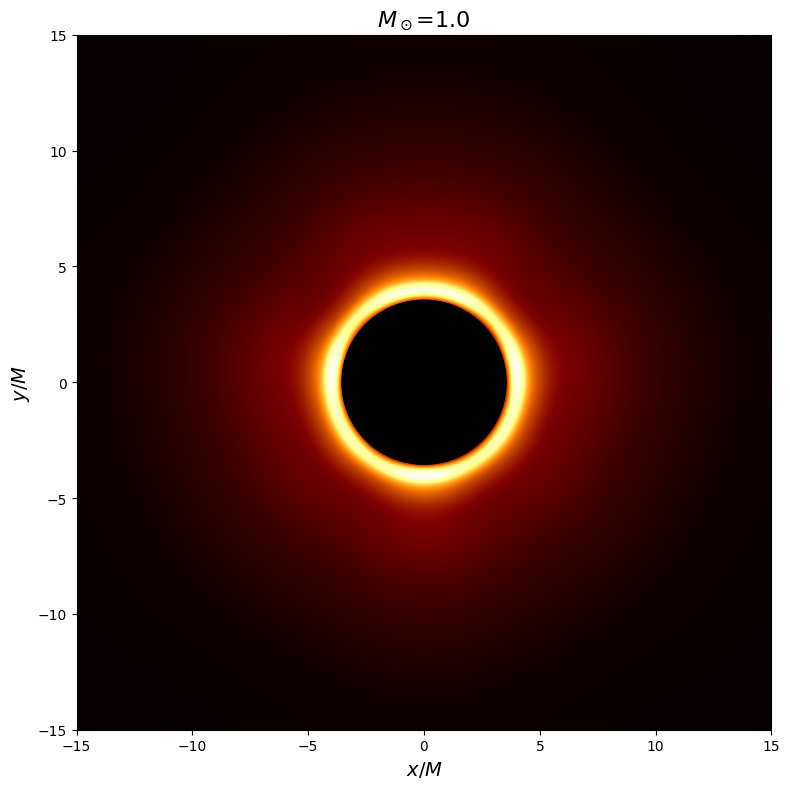}
\includegraphics[width=5cm]{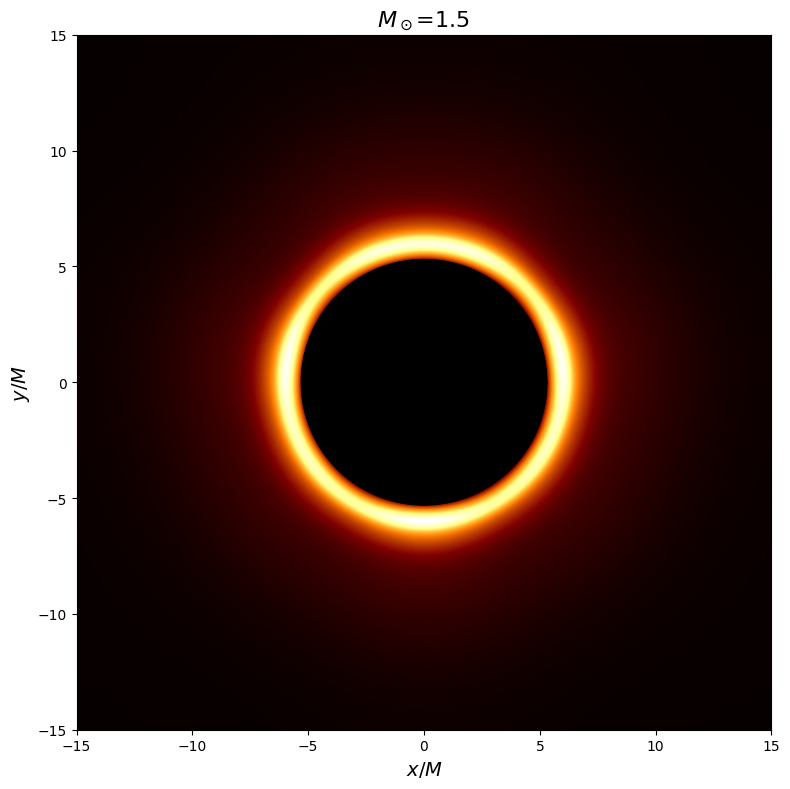}
\includegraphics[width=5cm]{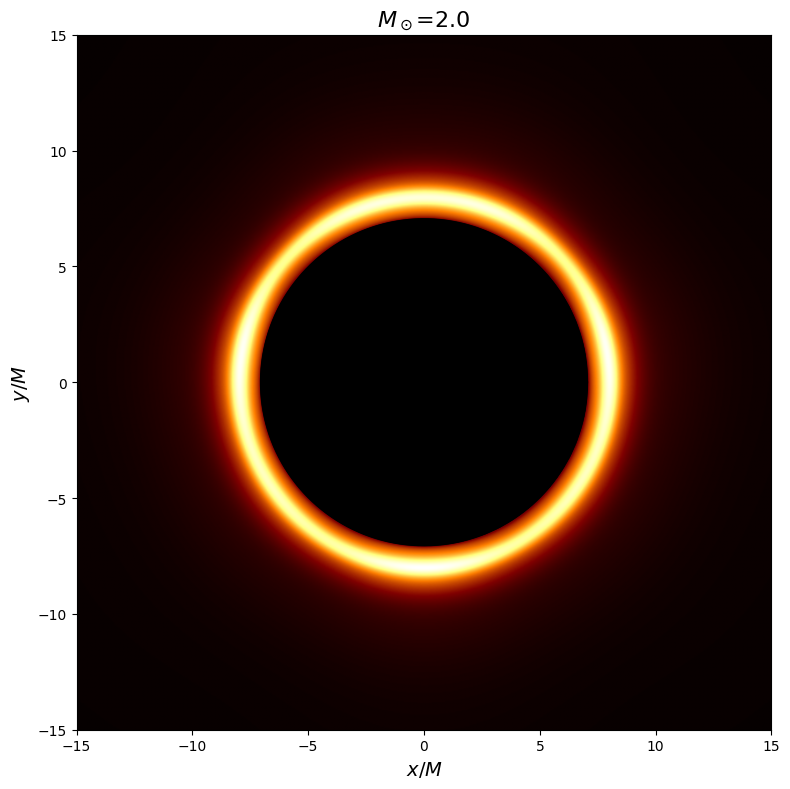}
	\caption{Shadow images of the BBMB black hole for representative values of the  mass $M(M_\odot)$.
}
 \label{GB-figure}
 \end{figure}
Assuming the observer is located on the equatorial plane $(\theta = \pi/2)$, the celestial coordinates in Eq.~(\ref{y1}) reduce to
\begin{eqnarray}
    X &=& -\xi, ~~~~~ Y = \pm \sqrt{\eta}.
\end{eqnarray}

Therefore, using the expression in Eq.~(\ref{xieta}), the shadow radius $r_{sh}$ of the present BBMB black hole can be expressed as 
\begin{eqnarray}
    r_{sh} = \sqrt{X^2 + Y^2} = \sqrt{\xi^2 +\eta}= \frac{r_{ph}}{\sqrt{f(r_{ph})}} = r_{ph}\left[1-\frac{2 M }{r_{ph}}+\frac{M^2}{r_{ph}^2}\right]^{-\frac{1}{2}}.\label{rs}
\end{eqnarray}
We present a graphical illustration of the shadow radius of the black hole under consideration in Fig.~\ref{fig14} for the representative values of the mass parameter $M = 0.2, 0.25, 0.3$ and $0.35$. From the figure, it is evident that the shadow radius increases monotonically with the mass $M$ of the black hole. This trend signifies that a more massive black hole casts a larger shadow due to stronger gravitational effects and enhanced bending of light rays in its vicinity.

\section{observations and conclusions:} \label{5}
In this work, we determined the angle of deflection around Bocharova-Bronnikov-Melnikov-Bekenstein (BBMB) black holes using three approaches: the RI method, the GB method and the strong lensing method. We showed a graphical comparison between the RI method and the GB method. Using three approaches, we studied image analysis of BBMB black holes.

For the Rindal-Ishak method, the deflection angles have been obtained in Eq.\eqref{RI-da}. The angle of deflection $\alpha^{RI}$ is plotted w.r.t impact parameter $b$, particle's velocity $v$ and the black hole's mass $M$ (see Fig. \ref{RI-plot}). In the Fig. \ref{RI-plot} the angle of deflection is decreasing while the impact parameter $b$, particle's velocity $v$ and black hole's mass $M$ increase.

For the Gauss-Bonnet method, the first approximation angle of deflection and the first approximation angle of deflection have been derived in Eqs.\eqref{GB-da1} and \eqref{GB-da2} respectively. The  deflection angle (first and second approximation) $\alpha^{GB(1)}$ and  $\alpha^{GB(2)}$ are plotted w.r.t impact parameter $b$, particle's velocity $v$ and the black hole's mass $M$ (See Fig. \ref{GB-plot1} and \ref{GB-plot2}). Similarly to the RI method,  the deflection angle is decreasing while the impact parameter $b$, particle's velocity $v$ and black hole's mass $M$ increase. It is quite interesting that both methods give the same type of plot.

We have tried to show a graphical comparison between the deflection angle $\alpha^{RI}$ and the first approximation deflection angle $\alpha^{GB(1)}$ w.r.t impact parameter $b$ (Left), particle's velocity $v$ (Middle) and black hole's mass $M$ (Right) using RI and GB methods in the Fig. \ref{comparison1} respectively. Interestingly, in the Fig. \ref{comparison1} at value $b=2$, $v=0.35$ and $M=5$ for both methods the angle of deflection remains same. We have given another comparison between the deflection angle $\alpha^{RI}$ and the second approximation deflection angle $\alpha^{GB(2)}$ w.r.t impact parameter $b$ (Left), particle's velocity $v$ (Middle) and black hole's mass $M$ (Right) using RI and GB methods in the Fig. \ref{comparison2} respectively. In the Fig. \ref{comparison2} at value $b=10.3$, $v=0.9$ and $M=0.97$ for both methods the angle of deflection remains same. The nature of the plot for the Rindler-Ishak method and Gauss-Bonnet method remains the same (see Figs. \ref{comparison1} and \ref{comparison2}).

We have tried to determine another angle of deflection using strong lensing for massless particles in the Eq. \eqref{SL-da-r0}. The angle of deflection $\alpha^{SL}$ is plotted with respect to the closest approach $r_0$ in the Fig. \ref{sl-r0}(right).  we have plotted the coefficients of lensing $\bar{a}$, $\bar{b}$ and $r_M$ as functions of $M$ in the Fig. \ref{sl-r0}(left). The function $r_M$ is
a straight line as given in Eq. \eqref{r-M} as $r_M$ = $2M$, But from
Eqs. \eqref{a-bar} and \eqref{b-bar} we have $\bar{a}$ and $\bar{b}$ as decreasing functions when $M$ increases.The deflection is decreasing as the closest approach increases (see Fig. \ref{sl-r0}). For the image analysis, we have tried to plot the graphs of $\widehat{\alpha}$ and $\phi-\beta$ as a function of $\phi$ in the Figs. 
 (\ref{pnalpha1}) and (\ref{pnalpha2}). And we have also plotted  $\widehat{-\alpha}$ and $-\phi-\beta$ as a function of $-\phi$ in Figs.~(\ref{pnalpha1}) and (\ref{pnalpha2}).  As a result, we can examine the pictures on both sides of the reference axis. For the Rindler-Ishak(left of figure), Gauss Bonnet methods(Middle of figure) and strong lensing(Right of figure), the total magnification $\mu$ is plotted in Fig. \ref{tmagni1}. The tangential $\mu_t$ Fand radial magnifications $\mu_r$ are plotted in Fig. \ref{radialmagni} for the Rindler-Ishak(left), Gauss-Bonnet(Middle) and strong lensing (Right). The locations of the radial critical curves (RCC) and tangential critical curves (TCC) are indicated by the points of singularities of radial magnifications $\mu_{r}$ and tangential magnifications $\mu_{t}$, respectively. In every instance, the magnification drops off sharply while $\phi$ is increased more. In addition, we analyze the shadow properties of the black holes and present a graphical illustration of the shadow radius in Fig.~\ref{fig14}. The results reveal a direct proportionality between the shadow radius and the black hole mass, indicating that an increase in mass enhances the gravitational field, intensifies light bending and consequently produces a larger shadow.

The scientific community may be motivated by this discovery to do more research in the vicinity involving significant massive particle's deflection around black holes. The neutrino can also be used as a test particle in future studies using cutting-edge equipment in order to potentially closely see black holes, which could be crucial in verifying the cosmic censorship conjecture in general relativity.\\

\textbf{Data Availability Statement:} No datasets we created or analysed during this study.

\section{Acknowledgments:}
The administrators of the Inter-University Centre for Astronomy and Astrophysics in Pune, India, are appreciated by FR, AI, and MKH for providing research facilities.  FR   is  also   thankful to ANRT, DST, RUSA2.0 and  DST FIST programme (  SR/FST/MS-II/2021/101(C))   for financial support respectively. AI is also appreciative of the financial assistance provided by CSIR, Govt. of India.

\nocite{*}
\bibliographystyle{unsrt}
\bibliography{refer}

\end{document}